\documentclass[aps,prl,reprint,superscriptaddress,amsmath,secnumarabic,nofootinbib,nobibnotes]{revtex4-2}
\usepackage[T1]{fontenc}
\usepackage{newtxtext,newtxmath}
\usepackage{graphicx}
\usepackage{microtype}
\usepackage{xcolor}
\definecolor{linkblue}{HTML}{145487}
\usepackage[colorlinks=true,allcolors=linkblue,pdfusetitle]{hyperref}

\renewcommand{\thesection}{\arabic{section}}

\makeatletter
\renewcommand{\fnum@figure}{\textbf{Fig.~\thefigure}}
\renewcommand{\@caption@fignum@sep}{\enspace\textbar\enspace}
\makeatother

\renewcommand{\vr}{\mathbf r}
\newcommand{\vR}{\mathbf R}
\newcommand{\dd}{\mathrm d}
\newcommand{\inner}[2]{\left\langle #1,#2\right\rangle}

\begin{document}

\title{Neural potential functional theory\texorpdfstring{\\}{}
for self-consistent electron densities, energies, and forces without orbitals}

\author{Danish Khan}
\affiliation{Division of Chemistry and Chemical Engineering, California Institute of Technology}
\author{Miguel Nouman}
\affiliation{Division of Chemistry and Chemical Engineering, California Institute of Technology}
\author{Sandeep Sharma}
\email[Corresponding author, ]{sandeeps@caltech.edu}
\affiliation{Division of Chemistry and Chemical Engineering, California Institute of Technology}
\affiliation{Marcus Center for Theoretical Chemistry, Pasadena, CA 91125, USA}
\hypersetup{pdfauthor={Danish Khan, Miguel Nouman, and Sandeep Sharma}}

\begin{abstract}
We introduce neural potential functional theory (NeuralPFT), an orbital-free
framework for spin-polarized electronic structure at sub-quadratic scaling.
An equivariant transformer learns the sum of occupied Kohn--Sham (KS)
eigenvalues as a scalar functional of the KS spin potentials, and
its functional derivative gives the spin density at
each self-consistent field (SCF) step.
Adding Hartree and exchange--correlation corrections to this sum
gives a variational total-energy functional that is stationary
at self-consistency, allowing evaluation of forces and dipole moments
without computing the density response.
On closed-shell organic molecules, NeuralPFT consistently converges within approximately ten SCF iterations, achieving substantially lower energy and density errors than a learned orbital-free density functional which remains variationally unstable at the same training set size.
Across closed and open-shell organic molecules, NeuralPFT
reduces errors in obtained spin-gaps, ionization potentials, electron affinities and fundamental gaps by 41–58$\%$ over the most competitive direct energy prediction models.
Depending on initialization and spin constraints, it recovers restricted, triplet and broken-symmetry solutions similar to unrestricted DFT calculations in carbenes.
In addition, NeuralPFT captures long-range charge redistribution upon protonation of carbon chains and generalizes to external electric fields unseen during training.
Compared to a state-of-the-art polarizable machine learning potential trained on the same zero-field geometries, NeuralPFT achieves 73–90\% lower errors in field-induced energy and force changes, dipole moments and polarizabilities.
Learning from SCF trajectories also allows us
to fine-tune the second-order response without Hessians at zero-fields, reducing
NeuralPFT's finite-field dipole and polarizability errors by a further 48\% each.
\end{abstract}
\maketitle

\section{Introduction}

In 1927, Heitler and London explained why two hydrogen atoms
bind~\cite{heitlerlondon}. That same year, Thomas and Fermi
independently approximated the kinetic energy of atomic electrons by
treating them locally as a uniform
gas~\cite{thomas1927,fermi1927,fermi1928}. Lieb and Simon later proved
that Thomas--Fermi theory gives the exact leading term in the energy
of a neutral atom at large nuclear
charge~\cite{liebsimon1973,liebsimon1977}. Yet it fails for the very
problem solved by Heitler and London. As Teller showed, \emph{no}
molecule binds in Thomas--Fermi theory~\cite{teller1962}.

Much of chemistry depends on small differences between large
electronic energies. In 1964, Hohenberg and Kohn~\cite{hohenbergkohn}
established that the ground-state density determines the external
potential up to a constant. A year later, Kohn and
Sham~\cite{kohnsham} made density functional theory (DFT) practical by
introducing noninteracting electrons in an effective potential chosen
to reproduce the interacting density. Evaluating their kinetic energy
from the occupied orbitals left only the exchange--correlation (XC)
functional to approximate. Even simple XC approximations gave useful
binding energies and relative stabilities of crystal
structures~\cite{becke2014,jones2015}.

At fixed composition and basis size per atom, doubling the number of
atoms doubles the size of the density representation but increases the
leading cost of dense diagonalization eightfold at each Kohn--Sham
(KS) self-consistent field (SCF) iteration~\cite{lindft}. Orbital-free
DFT (OF-DFT) avoids diagonalization by minimizing the energy with
respect to the density~\cite{ofreview}. This requires an explicit
noninteracting kinetic energy functional $T_s[\rho]$.

For the hydrogen molecule, whose two electrons share a single
spatial orbital in a spin-restricted calculation, the von
Weizs\"acker functional~\cite{weizsacker1935},
$T_{\rm W}[\rho]=\frac18\int|\nabla \rho|^2/\rho\,\dd\vr$, gives $T_s[\rho]$
exactly. For a slowly varying density the leading correction to
Thomas--Fermi theory is only $T_{\rm W}/9$~\cite{kirzhnits1957}.
Nonlocal functionals built to reproduce the Lindhard response of the
uniform electron gas~\cite{lindhard1954,wangteter,wgc} enabled
orbital-free calculations on a million aluminum
atoms~\cite{hungcarter}. Covalent bonding in small molecules
has proved much harder to describe~\cite{xia2012,mi2018,ofreview}.

In a pioneering application of machine learning (ML) to DFT,
Snyder and co-workers~\cite{snyder2012} learned $T_s[\rho]$ for
noninteracting fermions in one dimension with mean absolute errors
below 1\,kcal\,mol$^{-1}$. Finding the densities themselves,
however, required projecting the derivative onto a learned subspace.
While a functional can be remarkably accurate on a set of densities, it can also severely miss the slope between them. Several groups therefore
trained on both energies and functional
derivatives~\cite{meyer2020,remme2023}.
In M-OFDFT, Zhang and
co-workers~\cite{mofdft} obtained both along KS-DFT SCF trajectories.
Learning the derivative of $T_s$ amounts to inferring the KS
potential from the density, an inverse problem that can amplify
small density errors~\cite{umrigar1994,jensen2018,ksfno}.
Every KS calculation solves the converse problem of finding
the density in a given potential.

Yang, Ayers and Wu~\cite{yangayerswu}
formulated potential functional theory (PFT) as the dual of DFT, a
relation implicit in Lieb's formulation~\cite{lieb}. 
Gross and
Proetto~\cite{grossproetto} then developed the variational formulation of
KS-PFT.
Cangi and co-workers~\cite{cangi,cangigrossburke} then showed
that given the density as a functional of the potential, one can
recover the kinetic energy by integration along a path of potentials.

For ML, the choice of potential matters. Brockherde and
co-workers~\cite{brockherde2017} learned the map from the external
potential to the ground-state density. Such a model must learn, for
instance, how electrons screen an applied electric field. In KS theory
screening arises as the Hartree and XC potentials are updated to
self-consistency.

NeuralSCF~\cite{neuralscf} learns the update from one density to the
next. In earlier work~\cite{ksfno}, we retained the explicit Hartree
and XC updates and trained a Fourier neural operator (KS-FNO) to
predict the density in a restricted KS potential. 
Both works focused only on the spin-restricted formulation and converged the density without orbitals, but the final total energy was obtained via a diagonalization.

This last diagonalization can be removed while enforcing variational consistency using KS-PFT within a general spin-polarized framework. Consider a raise in the KS potential for spin $\sigma$ by a
constant $\lambda$ in a region $\Omega$. By the Hellmann--Feynman
theorem~\cite{hellmann1937,feynman}, the slope of the occupied KS
eigenvalue sum $\mathcal E$ at fixed spin populations gives the number
of electrons of that spin in $\Omega$,
\[
  \left.\frac{\dd\mathcal E}{\dd\lambda}\right|_{\lambda=0}
    =\int_\Omega \rho_\sigma(\vr)\,\dd\vr .
\]
Since $\Omega$ is arbitrary, the functional derivative of this one
scalar gives the spin density everywhere.

Here we learn the KS eigenvalue sum $\mathcal E$ as a functional of the spin
KS potentials, and obtain the variationally consistent spin-density corresponding to the potential via a functional derivative.
The model is then used to run self-consistent calculations of the electron density, total energy and Hellmann-Feynman forces at inference without diagonalizations.
We call this approach neural potential functional theory
(NeuralPFT). 
Every reference KS-DFT SCF step supplies both the value of this
functional and its derivative, the spin density. Subtracting the
potential energy of the auxiliary electrons from the sum gives their
kinetic energy directly. 
The density response, a second derivative of
the same scalar, is symmetric by construction~\cite{cangi,cangigrossburke}.

We train KSFormer, an equivariant transformer based on
EquiformerV3~\cite{equiformerv3}, on spin eigenvalue sums and spin
densities along KS-DFT trajectories (Fig.~\ref{fig:neuralpft-overview}).
KSFormer uses local attention, while the self-consistent Hartree
update enables global updates across the molecule.
Differentiating KSFormer's output with respect to Gaussian moments
of the spin potentials gives
the density coefficients in the same basis. We enforce the correct
number of electrons of each spin at every step.

Adding the Hartree and XC double-counting
corrections as well as the nuclear repulsion to the
eigenvalue sum provides the total energy functional~\cite{harris,foulkes}.
At self-consistency, the resulting total-energy is variational, such that
small errors in the self-consistent density affect the energy
only at second order. Stationarity also allows us to evaluate
forces and dipole moments without computing the orbital or
density response
(Sec.~\ref{sec:stationarity}).
With Ewald electrostatics~\cite{sharmabeylkin}, each SCF iteration costs
$O(N+N_g\log N_g)$ for $N$ atoms and $N_g$ points on the long-range
Fourier grid, in a fixed basis size per atom.

We first show that NeuralPFT converges consistently on closed-shell
QM9~\cite{qm9} molecules in about ten iterations on average, with a mean
relative $L_1$ density error of $0.61\%$, compared with $7.34\%$
for M-OFDFT~\cite{mofdft}, a learned orbital-free density functional.
We then return to the problem of small differences between large
energies, where we compare NeuralPFT with three direct energy prediction
models, eSEN~\cite{esen}, DimeNet++-SC~\cite{dimenet,spooky} and
KSFormer (Direct), all trained on the same 4,096 electronic states.
While the four models achieve similar total-energy errors on QM9,
the self-consistent ground-state energies from NeuralPFT yield the
most accurate energy differences across spin and charge states.
For spin gaps, ionization potentials,
electron affinities and fundamental gaps, NeuralPFT reduces mean
absolute errors by 41--58\% relative to the best direct model for
each property. In two carbenes it recovers the reversal in energy
ordering of the triplet and broken-symmetry solutions, although every
$M_S=0$ training
trajectory was spin-restricted. Finally, protonating one end of a
ten-carbon chain increases the Hirshfeld charge~\cite{hirshfeld} on
the opposite terminal carbon by $0.133\,e$ in NeuralPFT and
$0.134\,e$ in the reference DFT calculation.
For external
fields unseen during training, NeuralPFT reduces the mean absolute
errors in the field-induced energy and force changes by 76\% and 90\%,
respectively, relative to MACE-POLAR-1~\cite{macepolar} trained on the
same zero-field geometries.
By exploiting the response information encoded in zero-field SCF trajectories, we further fine-tune NeuralPFT without computing Hessians and reduce its mean absolute errors in finite-field dipole moments and polarizabilities by 48\% each.

\section{Theory}

\subsection{Kohn--Sham potential functional theory}
\label{sec:ks-pft}

Kohn--Sham density functional theory (KS-DFT) represents the ground-state
density of an interacting electron system by that of an auxiliary
system of noninteracting electrons~\cite{hohenbergkohn,kohnsham}.
Kohn--Sham potential functional theory
(KS-PFT)~\cite{grossproetto,cangi,cangigrossburke} takes the effective
KS potential as its basic variable. This potential acts as the external
one-body potential of the auxiliary system.

We consider isolated molecules at fixed nuclear positions $\vR$,
with collinear spin and fixed integer populations
$(N_\uparrow,N_\downarrow)$. In atomic units the spin-resolved KS
equations for spin-orbitals $\phi_{i\sigma}$ are~\cite{barthhedin}
\begin{equation}
  \begin{gathered}
    \hat h_{s,\sigma}\phi_{i\sigma}=\varepsilon_{i\sigma}\phi_{i\sigma},\\
    \rho_\sigma(\vr)=\sum_{i=1}^{N_\sigma}|\phi_{i\sigma}(\vr)|^2,
    \qquad \rho=\rho_\uparrow+\rho_\downarrow .
  \end{gathered}
  \label{eq:ks}
\end{equation}
The local KS spin potential is
\begin{equation}
  v_{s,\sigma}(\vr)=v_{\rm ext}(\vr)
  +\underbrace{\int\frac{\rho(\vr')}{|\vr-\vr'|}\,\dd\vr'}_{v_{\rm H}[\rho](\vr)}
  +\underbrace{\frac{\delta E_{\rm xc}[\rho_\uparrow,\rho_\downarrow]}
                    {\delta \rho_\sigma(\vr)}}_{v_{{\rm xc},\sigma}(\vr)} .
  \label{eq:ks-potential}
\end{equation}
\begin{figure*}[p]
  \centering
  \includegraphics[width=\linewidth]{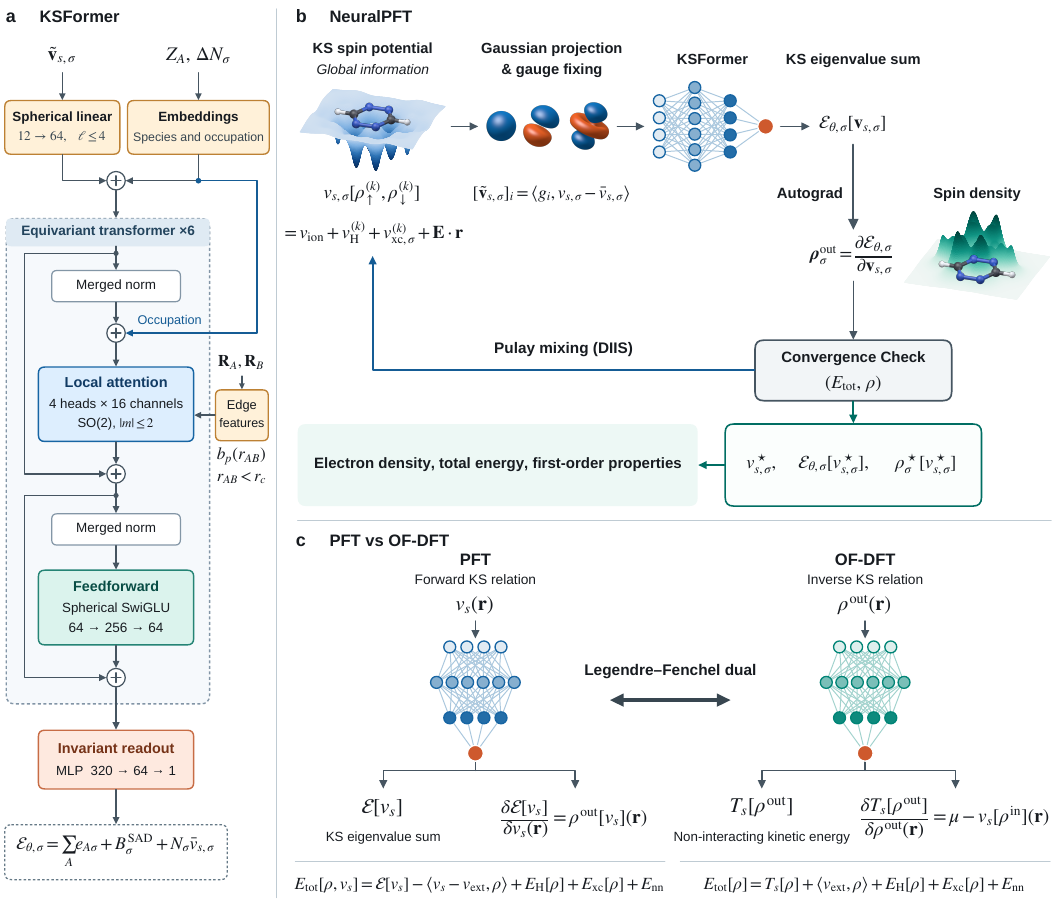}
  \caption[KSFormer and neural potential functional theory]{%
    \textbf{KSFormer and neural potential functional theory.}
    \textbf{a}, KSFormer combines Gaussian moments of the centred
    Kohn--Sham (KS) spin potential, $\tilde{\mathbf v}_{s,\sigma}$, with
    embeddings of atomic species $Z_A$ and occupation
    $\Delta N_\sigma=2N_\sigma-N_0$, where $N_\sigma$ is the spin
    population and $N_0$ is the neutral electron count.
    Six equivariant transformer blocks use merged normalization and
    spherical SwiGLU feedforward layers from EquiformerV3~\cite{equiformerv3}.
    Each block adds the occupation embedding before applying local
    attention over neighbouring atoms within a cutoff $r_c$.
    Radial features $b_p(r_{AB})$ modulate pairwise messages and give
    each attention head a distance-dependent bias. Within each message,
    scalar channels gate the higher-degree components. A shared multilayer perceptron
    (MLP) maps invariant features to atomic contributions $e_{A\sigma}$.
    To predict the KS eigenvalue sum $\mathcal{E}_{\theta,\sigma}$ for
    spin channel $\sigma$, we add the atomic contributions, a baseline
    $B_\sigma^{\rm SAD}$ derived from a superposition of atomic densities
    (SAD), and the analytic correction $N_\sigma\bar v_{s,\sigma}$.
    Adding a constant $c$ to the spin potential leaves the centred moments unchanged
    and shifts the energy by $N_\sigma c$. The resulting density therefore
    conserves the electron number in each spin channel at every step,
    $\int\rho_\sigma^{\rm out}(\vr)\,\dd\vr=N_\sigma$.
    \textbf{b}, Starting from the SAD guess density, at step $k$, NeuralPFT constructs the KS spin potential using the local ionic potential
    $v_{\rm ion}$ and the Hartree and exchange--correlation potentials
    of the input densities. 
    A uniform applied electric field $\mathbf E$
    adds $\mathbf E\cdot\vr$ to both spin potentials.
    The $s$, $p_z$ and $d_{z^2}$ examples show positive (blue) and
    negative (orange) isosurfaces of Gaussian basis functions.
    Differentiating $\mathcal{E}_{\theta,\sigma}$ with respect to the raw moments
    $[\mathbf v_{s,\sigma}]_i=\langle g_i,v_{s,\sigma}\rangle$ gives
    the output density coefficients $\boldsymbol{\rho}_\sigma^{\rm out}$.
    Pulay mixing with direct inversion in the iterative subspace (DIIS)~\cite{pulaydiis} updates the input until the densities and total
    energy converge. At convergence, the spin densities sum to the
    electron density $\rho^\star=\rho_\uparrow^\star+\rho_\downarrow^\star$.
    We combine the spin KS eigenvalue sums and spin densities to obtain the
    total energy $E_{\rm tot}^\star$. Stationarity allows us to evaluate
    first-order properties such as forces and dipole moments without
    computing the orbital or density response (Sec.~\ref{sec:stationarity}).
    The surfaces show the input potential and output spin density in
    the molecular plane at the first zero-field reference step for
    1,2,4,5-tetrazine. 
    \textbf{c}, In potential functional theory (PFT), the KS eigenvalue sum
    $\mathcal{E}[v_s]$ includes only occupied states. Its derivative with
    respect to the generating $v_s$ at fixed spin populations gives the output density
    $\rho^{\rm out}[v_s]$. In orbital-free
    density functional theory (OF-DFT), the derivative of the non-interacting
    kinetic energy $T_s[\rho^{\rm out}]$ gives the kinetic potential
    $\mu-v_s[\rho^{\rm in}]$, which is the inverse of the relation traversed by regular KS calculations. 
    The duality holds for a local Hamiltonian
    at fixed particle number, with $\mu$ fixing the potential offset.
    Spin indices are suppressed in \textbf{c}.
    See Methods, Secs.~\ref{sec:gauge} (Gaussian moments),
    \ref{sec:ksformer-implementation} (KSFormer), \ref{sec:scf-inference} (SCF
    updates) and~\ref{sec:forces} (forces).}
  \label{fig:neuralpft-overview}
\end{figure*}%
Here $v_{\rm ext}$ includes the attraction to the nuclei and the
potential due to any applied electric field. Both spin channels
experience the same Hartree potential, whereas the exchange--correlation
(XC) potential can differ between them. The one-electron Hamiltonian is
\begin{equation}
  \hat h_{s,\sigma}=\hat T+v_{s,\sigma}(\vr),
  \qquad \hat T=-\tfrac12\nabla^2 .
  \label{eq:ks-hamiltonian}
\end{equation}
Let $\hat P_\sigma=\sum_{i=1}^{N_\sigma}
|\phi_{i\sigma}\rangle\langle\phi_{i\sigma}|$ denote the occupied
projector and $\hat P=\hat P_\uparrow+\hat P_\downarrow$ the
spin-summed one-particle density matrix.
With~$\inner{v}{\rho}=\int v(\vr)\rho(\vr)\,\dd\vr$ and
$v_s=\{v_{s,\uparrow},v_{s,\downarrow}\}$, the energy of the auxiliary
system is
\begin{equation}
  \begin{aligned}
    \mathcal E[v_s]
    &=\operatorname{Tr}(\hat P\hat T)
      +\sum_\sigma\inner{v_{s,\sigma}}{\rho_\sigma}\\
    &=\sum_\sigma\operatorname{Tr}(\hat P_\sigma\hat h_{s,\sigma})
      =\sum_\sigma\sum_{i=1}^{N_\sigma}\varepsilon_{i\sigma}[v_{s,\sigma}] .
  \end{aligned}
  \label{eq:band}
\end{equation}
The trace is stationary under orbital variations that preserve
orthonormality. At fixed $\vR$ and $N_\sigma$, the
Hellmann--Feynman theorem~\cite{feynman} therefore gives, wherever
$\mathcal E$ is differentiable,
\begin{equation}
  \delta\mathcal E=\sum_\sigma
     \operatorname{Tr}(\hat P_\sigma\,\delta v_{s,\sigma})
  \;\Longrightarrow\;
  \frac{\delta\mathcal E[v_s]}{\delta v_{s,\sigma}(\vr)}
     =\rho_\sigma[v_s](\vr).
  \label{eq:density}
\end{equation}

For the spin densities $\rho_\sigma$ generated by $v_s$, subtracting
$\sum_\sigma\inner{v_{s,\sigma}}{\rho_\sigma}$ from the KS
eigenvalue sum in Eq.~\eqref{eq:band} leaves the
noninteracting kinetic energy.
Restoring the coupling to
$v_{\rm ext}$ and add the Hartree, XC and nuclear energies
provides the total-energy functional
\begin{equation}
  \begin{aligned}
    E_{\rm tot}[\{\rho_\sigma\},v_s]
      &=\mathcal E[v_s]-\sum_\sigma\inner{v_{s,\sigma}-v_{\rm ext}}{\rho_\sigma}\\
      &\quad+E_{\rm H}[\rho]+E_{\rm xc}[\rho_\uparrow,\rho_\downarrow]+E_{\rm nn}.
  \end{aligned}
  \label{eq:total}
\end{equation}

\paragraph{Duality with orbital-free density functional theory.}
Orbital-free DFT (OF-DFT) expresses the noninteracting kinetic
energy $\operatorname{Tr}(\hat P\hat T)$ in Eq.~\eqref{eq:band} as
a density functional $T_s[\rho]$~\cite{ofreview}. Suppressing spin as in
Fig.~\ref{fig:neuralpft-overview}\textbf{c}, we obtain
\begin{equation}
  E_{\rm tot}[\rho]=T_s[\rho]+\inner{v_{\rm ext}}{\rho}
             +E_{\rm H}[\rho]+E_{\rm xc}[\rho]+E_{\rm nn}.
  \label{eq:of-energy}
\end{equation}
Let $N_e=N_\uparrow+N_\downarrow$ be the electron count.
On the set $\mathcal D_{N_e}$ of admissible $N_e$-electron densities, the
ensemble kinetic energy $T_s[\rho]$ and the KS eigenvalue sum form a
Legendre--Fenchel dual pair~\cite{cangigrossburke,lieb},
\begin{equation}
  \begin{aligned}
    \mathcal E[v_s]&=\inf_{\rho\in\mathcal D_{N_e}}\big\{T_s[\rho]+\inner{v_s}{\rho}\big\},\\
    T_s[\rho]&=\sup_{v_s}\big\{\mathcal E[v_s]-\inner{v_s}{\rho}\big\}.
  \end{aligned}
  \label{eq:ks-duality}
\end{equation}
For a density $\rho$ generated by $v_s$, both extrema recover
$\mathcal E[v_s]=T_s[\rho]+\inner{v_s}{\rho}$. Where the derivatives exist,
minimizing Eq.~\eqref{eq:of-energy} subject to $\int \rho(\vr)\,\dd\vr=N_e$
gives the Euler equation
\begin{equation}
   v_{\rm kin}[\rho](\vr)\equiv\frac{\delta T_s[\rho]}{\delta \rho(\vr)}
     =\mu-v_s[\rho](\vr).
   \label{eq:of-euler}
\end{equation}
The Lagrange multiplier $\mu$ enforces particle number. The derivative of $T_s$ fixes
$v_s$ up to this constant, while the derivative of $\mathcal E$ gives
the corresponding density (Eq.~\eqref{eq:density}).

\subsection{Learning the potential functional}
\label{sec:learning-pft}

Diagonalizing the KS Hamiltonian yields the auxiliary orbitals
(Eq.~\eqref{eq:ks}) and the KS eigenvalue sum (Eq.~\eqref{eq:band}).
For $N$ atoms at fixed basis size per atom, dense diagonalization
costs $O(N^3)$ per self-consistent field (SCF) step~\cite{lindft}.

The duality in Eq.~\eqref{eq:ks-duality} suggests two ways to
bypass this cubic bottleneck (Fig.~\ref{fig:neuralpft-overview}\textbf{c}).
OF-DFT approximates $T_s[\rho]$. In neural potential functional
theory (NeuralPFT), we learn the dual functional $\mathcal E[v_s]$.
This replaces diagonalization with a model we can evaluate and
differentiate at sub-quadratic cost (Sec.~\ref{sec:ksformer}).
\[
  v_{s,\sigma}
  \xrightarrow{\;\text{NeuralPFT}\;}
  \mathcal E_{\theta,\sigma}[v_{s,\sigma}]
  \xrightarrow{\;\delta/\delta v_{s,\sigma}(\vr)\;}
  \widehat{\rho}_\sigma(\vr).
\]

Hence, the spin densities are obtained by differentiating the eigenvalue
sum $\mathcal E_\theta=\sum_\sigma\mathcal E_{\theta,\sigma}$
used in Eq.~\eqref{eq:total} for the total energy, coupling the three quantities together.

Each reference SCF step supplies both targets at the same
potential, even before convergence (Eq.~\eqref{eq:density},
Fig.~\ref{fig:neuralpft-overview}\textbf{b}). Unless otherwise stated,
we train on every step of each trajectory, from the initial guess
to self-consistency (Methods, Sec.~\ref{sec:reference-scf}).

To give the model a compact input, we project each KS spin
potential onto atom-centred Gaussian-type orbitals $g_i$.
By the chain rule, derivatives of the eigenvalue sum with
respect to these moments $m_{i\sigma}$ give the density coefficients,
\begin{equation}
  \begin{aligned}
    m_{i\sigma}&=\int g_i(\vr)\,v_{s,\sigma}(\vr)\,\dd\vr
        =\inner{g_i}{v_{s,\sigma}},\\
    \widehat{\rho}_\sigma(\vr)
        &=\sum_i c_{i\sigma}^{\rm out}g_i(\vr),\qquad
    c_{i\sigma}^{\rm out}=\frac{\partial\mathcal E_{\theta,\sigma}}
            {\partial m_{i\sigma}}.
  \end{aligned}
  \label{eq:scf-moments}
\end{equation}
We fix the gauge for each spin and restore the energy shift
$N_\sigma a_\sigma$ for a constant potential offset $a_\sigma$.
This enforces $\int\widehat{\rho}_\sigma(\vr)\,\dd\vr=N_\sigma$ at every
step (Methods, Sec.~\ref{sec:gauge}).

Fitting the eigenvalue sum alone leaves its derivative
underdetermined. We fit both by minimizing the Sobolev
loss~\cite{sobolev}, averaged first over occupied spin channels
and then over all training steps $\mathcal T$ (Methods, Sec.~\ref{sec:sobolev}),
\begin{equation}
  \mathcal L(\theta)=\mathbb E_{\mathcal T}\!\left[
  \begin{aligned}
      &\lambda_{\mathcal E}
      \big|\mathcal E_{\theta,\sigma}-\mathcal E_\sigma^{\rm ref}\big|\\
      &+\lambda_{\rho}\int
        \left|\frac{\delta\mathcal E_{\theta,\sigma}}{\delta v_{s,\sigma}(\vr)}
          -\rho_\sigma^{\rm out,ref}(\vr)\right|^2\dd\vr
  \end{aligned}\right].
  \label{eq:loss}
\end{equation}

A small integrated density error can still lead to a large
error in the electronic field at a nucleus. For the all-electron
carbon chains, we therefore augment Eq.~\eqref{eq:loss} with a
term penalizing errors in the electronic contribution to the
Hellmann--Feynman forces. 
At fixed geometry, the output
density at each SCF step still supplies a distinct electronic
force target (Methods, Secs.~\ref{sec:reference-scf}
and~\ref{sec:sobolev}).
\newpage
\subsection{Hessian-free second-order supervision from~SCF~trajectories}
\label{sec:response-theory}

The SCF steps that constrain the value and slope of
$\mathcal E$ in Eq.~\eqref{eq:loss} also probe its curvature.
Differentiating Eq.~\eqref{eq:density} once more
at fixed nuclei and spin populations gives the static
independent-particle KS response. Suppressing spin indices,
\begin{equation}
  \chi_s[v_s](\vr,\vr')
  =\frac{\delta\rho^{\rm out}[v_s](\vr)}{\delta v_s(\vr')}
  =\frac{\delta^2\mathcal E[v_s]}
        {\delta v_s(\vr)\,\delta v_s(\vr')}.
  \label{eq:ks-response}
\end{equation}
In a basis of $M$ potential moments, direct supervision of
the full Hessian would require $O(M^2)$ reference elements
per step. Training would also require differentiating the
predicted Hessian with respect to the model parameters.

A reference SCF trajectory already samples the action of this operator.
Let $\delta_k x=x^{(k+1)}-x^{(k)}$ denote the difference
between consecutive SCF steps at the same geometry. 
For small
changes in the KS potential along a smooth branch,
\begin{equation}
  \begin{aligned}
    \delta_k\rho^{\rm out}(\vr)
      &=\int\chi_s[v_s^{(k)}](\vr,\vr')\,
                \delta_k v_s(\vr')\,\dd\vr'\\
      &\quad+O(\|\delta_k v_s\|^2).
  \end{aligned}
  \label{eq:trajectory-response}
\end{equation}
Both output densities are already available from the reference
diagonalizations. Fitting their difference constrains the
action of the Hessian along $\delta_k v_s$ using only first
derivatives of $\mathcal E_\theta$ with respect to the
potential (Methods, Sec.~\ref{sec:response-training}).

An applied field perturbs $v_{\rm ext}$. The induced density
also changes the Hartree and XC potentials. Linearizing
Eq.~\eqref{eq:ks-potential} about a self-consistent solution
gives $\delta v_s=\delta v_{\rm ext}+f_{\rm Hxc}\,\delta\rho$,
where $f_{\rm Hxc}=\delta(v_{\rm H}+v_{\rm xc})/\delta\rho$.
Combining this relation with $\delta\rho=\chi_s\delta v_s$
gives the screened response $\chi=\delta\rho/\delta v_{\rm ext}$,
\begin{equation}
  \chi=\chi_s+\chi_s f_{\rm Hxc}\chi .
  \label{eq:screened-response}
\end{equation}
In NeuralPFT, the curvature of $\mathcal E_\theta$ determines
the independent-particle response $\chi_s$. By converging
the SCF cycle at each applied field we include the Hartree
and XC screening in the molecular polarizability without
explicitly constructing either response function.
This is demonstrated in Figure 5.

\subsection{Machine learning model}
\label{sec:ksformer}

Like the electronic field at a nucleus, the KS potential near
each atom depends on charges throughout the molecule
(Eq.~\eqref{eq:ks-potential}). Its moments also encode the
spin-dependent XC potential and any applied field. At each SCF
step, the Hartree update (Sec.~\ref{sec:self-consistency}) lets a
change in density near one atom affect the input at every other
atom. KSFormer can therefore use local attention while NeuralPFT
as a whole remains non-local.

An equivariant transformer combines the angular information in
the Gaussian moments of neighbouring atoms~\cite{equiformerv2,equiformerv3}.
Each training example then constrains both predictions for every
orientation of the molecule.

For a rotation $Q$, let $v_{s,\sigma}^Q(\vr)=v_{s,\sigma}(Q^{-1}\vr)$.
Rotating the nuclei and potential together leaves the KS eigenvalue
sum unchanged and rotates the spin density with the molecule,
\begin{equation}
  \begin{aligned}
    \mathcal E_{\theta,\sigma}[v_{s,\sigma}^Q;Q\vR]
      &=\mathcal E_{\theta,\sigma}[v_{s,\sigma};\vR],\\
    \widehat{\rho}_\sigma^Q(\vr)&=\widehat{\rho}_\sigma(Q^{-1}\vr).
  \end{aligned}
  \label{eq:ksformer-rotation}
\end{equation}
In NeuralPFT the second relation follows by differentiating
the first with respect to the potential.

We adapt the EquiformerV3~\cite{equiformerv3} backbone for
KSFormer (Fig.~\ref{fig:neuralpft-overview}\textbf{a}).
On each atom we combine the
centred potential moments, represented as spherical tensors,
with an embedding of the atomic species.
At a given potential,
the spin population determines how many eigenvalues enter the
sum. We therefore condition each attention layer on the occupation
$\Delta N_\sigma=2N_\sigma-N_0$, where $N_0$ is the neutral
electron count. Both spins share the same network.

Each of the six blocks combines the spherical feedforward
layer of EquiformerV3 with gated attention adapted from
NeuralSCF~\cite{neuralscf}. An atom attends to neighbours within
a radius $r_c$. The attention weights depend on the potential
moments and can therefore change at each SCF step even at fixed
geometry. Each atom contributes a rotationally invariant scalar
correction to a baseline whose derivative gives a superposition
of atomic densities (Methods, Sec.~\ref{sec:gauge}).
At fixed $r_c$ and bounded local atomic density, evaluating
the eigenvalue sum and differentiating it for the density
each cost $O(N)$ once the neighbour list is built.
For full details of the KSFormer architecture, see Methods,
Sec.~\ref{sec:ksformer-implementation}.

\subsection{Self-consistent inference as global message passing}
\label{sec:self-consistency}

In Eq.~\eqref{eq:total} we treat the spin densities
$\{\rho_\sigma\}$ and KS spin potentials
as independent variables~\cite{englertschwinger,trappedpft,harris,foulkes,foulkesghf}.
Replacing the KS eigenvalue sum $\mathcal E$ by its learned
approximation $\mathcal E_\theta$ gives the total-energy functional used in NeuralPFT,
\begin{equation}
  \begin{aligned}
    E_\theta[\{\rho_\sigma\},v_s;\vR]
      &=\mathcal E_\theta[v_s;\vR]
       -\sum_\sigma\inner{v_{s,\sigma}-v_{\rm ext}}{\rho_\sigma}\\
      &\quad+E_{\rm H}[\rho]+E_{\rm xc}[\rho_\uparrow,\rho_\downarrow]
       +E_{\rm nn}.
  \end{aligned}
  \label{eq:stationary}
\end{equation}
At fixed spin populations, stationarity with respect to the
densities and potentials gives the coupled equations
\begin{equation}
  \begin{aligned}
    v_{s,\sigma}^\star
       &=v_{\rm ext}+v_{\rm H}[\rho^\star]
          +v_{{\rm xc},\sigma}[\rho_\uparrow^\star,\rho_\downarrow^\star],\\
    \rho_\sigma^\star
       &=\left.\frac{\delta\mathcal E_\theta}{\delta v_{s,\sigma}}
           \right|_{v_s^\star}.
  \end{aligned}
  \label{eq:fixedpoint}
\end{equation}
NeuralPFT follows the standard KS-DFT cycle with KSFormer
replacing orbital diagonalization (Fig.~\ref{fig:neuralpft-overview}\textbf{b}).
Starting from atomic densities, we build the KS spin potentials,
differentiate the learned eigenvalue sum and mix the resulting
densities using Pulay's direct inversion in the iterative subspace
(DIIS)~\cite{diis,pulaydiis}. We compute the ground-state total
energy $E_\theta^\star$ from Eq.~\eqref{eq:total} above using the
converged KS spin potentials, spin densities and predicted KS
eigenvalue sum $\mathcal E_\theta$.

The SCF cycle alternates local attention in KSFormer with
global message passing~\cite{gilmer2017} through the Hartree
potential. In the Gaussian basis, atom $A$ receives the sum
$\mathbf m_A^{\rm H}=\sum_B\mathbf J_{AB}\mathbf c_B$
(Methods, Eq.~\eqref{eq:iterated-moments}). Each message
$\mathbf J_{AB}\mathbf c_B$ is the contribution of the density
centred on $B$ to the Hartree moments on $A$. The geometry
fixes the Coulomb integrals $\mathbf J_{AB}$, while each SCF
step updates the spin-summed density coefficients $\mathbf c_B$.

Evaluating this sum directly costs $O(N^2)$ for $N$ atoms.
Fast Fourier transforms (FFTs) can avoid the pairwise sum,
but sampling the full density would require a fine grid
to resolve the sharp peaks near nuclei. To retain subquadratic
scaling on a coarse grid, we apply the Ewald
decomposition~\cite{sharmabeylkin,pme} to both the ionic part
of $v_{\rm ext}$ and the Hartree potential in
Eq.~\eqref{eq:ks-potential},
\begin{equation}
  \frac{1}{r}=
  \underbrace{\frac{\operatorname{erfc}(\omega r)}{r}}_{\text{short range}}
  +\underbrace{\frac{\operatorname{erf}(\omega r)}{r}}_{\text{long range}} .
  \label{eq:scf-ewald}
\end{equation}
Here $r$ is the separation and $\omega$ the range parameter.
We evaluate the short-range contributions to both potentials
locally, exploiting their analytic forms and rapid spatial decay.
At bounded atomic density, fixed cutoffs leave $O(N)$ atom pairs.
We compute the ionic potential once per geometry and add
any applied field term $\mathbf E\cdot\vr$ analytically.
We update the Hartree potential at each SCF step, reusing
the precomputed short-range integrals. Its long-range
contribution requires only a smoothed density, allowing
FFTs on a coarse grid of $N_g$ points with 0.90~bohr spacing
even in all-electron calculations.
With local XC quadrature and KSFormer, each SCF step costs
$O(N+N_g\log N_g)$, or
$O(N\log N)$ for $N_g=O(N)$ (Methods, Sec.~\ref{sec:scf-inference}).

\subsection{Variational structure and first energy derivatives}
\label{sec:stationarity}

NeuralPFT is variational in the sense that its total-energy
functional is stationary at self-consistency
(Eq.~\eqref{eq:fixedpoint}). For a given model, the total
energy error near SCF convergence is therefore second order
in the density error~\cite{harris,foulkes,foulkesghf}.

To see why, vary the input spin densities in
Eq.~\eqref{eq:stationary} at fixed nuclei, field and spin
populations. The terms proportional to $\delta\rho_\sigma$
cancel by Eq.~\eqref{eq:ks-potential}. The remaining term,
\begin{equation}
  \delta E_\theta
    =\sum_\sigma\inner{\widehat{\rho}_\sigma-\rho_\sigma}
                         {\delta v_{s,\sigma}},
  \label{eq:energy-variation}
\end{equation}
vanishes when the output and input densities agree.

The learned eigenvalue sum contributes a separate error.
For a nearby KS reference solution with $\mathcal E$ in place
of $\mathcal E_\theta$, a Taylor expansion of $E_\theta$
about the NeuralPFT solution gives
\begin{equation}
  \begin{aligned}
    E_\theta^\star-E_{\rm ref}^\star
      &=\mathcal E_\theta[v_s^{\rm ref}]-\mathcal E[v_s^{\rm ref}]\\
      &\quad+O\!\left(\sum_\sigma
         \|\rho_\sigma^\star-\rho_\sigma^{\rm ref}\|^2\right).
  \end{aligned}
  \label{eq:energy-error}
\end{equation}
This motivates fitting both the eigenvalue sum and the
density in Eq.~\eqref{eq:loss}.

Stationarity also gives the Hellmann--Feynman
relation~\cite{hellmann1937,feynman,helgakergrad}. We can
evaluate first energy derivatives at the ground-state density
and KS potentials without computing the orbital or density
response. For a perturbation $\lambda$,
\begin{equation}
  \begin{aligned}
    \frac{\dd E_\theta^\star}{\dd\lambda}
      &=\left.\frac{\partial E_\theta}{\partial\lambda}
          \right|_{\{\rho_\sigma^\star\},v_s^\star}\\
      &=\inner{\rho^\star}{\partial_\lambda v_{\rm ext}}
        +\partial_\lambda E_{\rm nn}
        +\left.\partial_\lambda\mathcal E_\theta\right|_{v_s^\star}.
  \end{aligned}
  \label{eq:hellmann-feynman}
\end{equation}
Taking $\lambda$ to be a field component or a nuclear
coordinate gives the all-electron dipole and forces, respectively,
\begin{equation}
  \begin{aligned}
    \boldsymbol\mu&=-\nabla_{\mathbf E}E_\theta^\star
      =\sum_A Z_A\vR_A-\inner{\vr}{\rho^\star},\\
    \mathbf F_A^{\rm HF}&=Z_A\int \rho^\star(\vr)
       \frac{\vr-\vR_A}{|\vr-\vR_A|^3}\,\dd\vr
       -\nabla_A E_{\rm nn},\\
    \mathbf F_{A,\theta}^{\rm grad}&=-\nabla_A E_\theta^\star
      =\mathbf F_A^{\rm HF}
       -\left.\nabla_A\mathcal E_\theta\right|_{v_s^\star}.
  \end{aligned}
  \label{eq:first-derivatives}
\end{equation}
Here $-\nabla_A E_{\rm nn}$ includes nuclear repulsion and
the force $Z_A\mathbf E$ from the applied field
(Methods, Eq.~\eqref{eq:scf-hf}).
At fixed $v_s$, $\mathcal E_\theta$ is independent of the field
but depends on the nuclear positions through the Gaussian
centres and KSFormer. The electrostatic Hellmann--Feynman
force $\mathbf F_A^{\rm HF}$ can therefore differ from the
negative energy gradient. For Fig.~\ref{fig:field-response},
we combine zero-field Hellmann--Feynman forces with the negative
gradient of the field-induced energy change
(Methods, Sec.~\ref{sec:forces}).

\section{Results}

\subsection{Learning and self-consistency on QM9}

\begin{figure*}[!t]
  \centering
  \includegraphics[width=.96\linewidth]{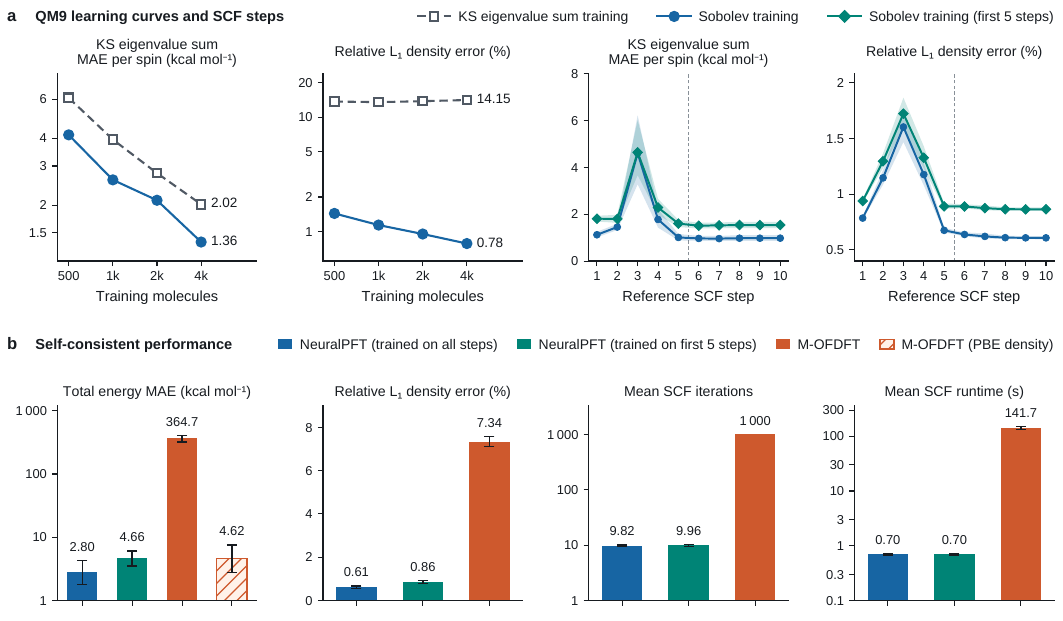}
  \caption[Learning curves and self-consistent predictions on closed-shell QM9]{%
    \textbf{Learning curves and self-consistent predictions on QM9.}
    We trained all nine NeuralPFT models for 100 epochs.
    \textbf{a}, Mean absolute error (MAE) in the Kohn--Sham (KS) eigenvalue
    sum per spin and mean relative density error on 500 held-out molecules.
    The left pair shows means over 6,986 reference KS self-consistent field (SCF)
    steps for nested training sets of 500 to 4,000 molecules. 
    Open squares
    indicate training on the KS eigenvalue sum alone. 
    Blue circles
    indicate joint training on this sum and the density via a Sobolev loss over the model's derivative.
    Both density curves use the derivative of the predicted eigenvalue
    sum with respect to the input potential.
    The right pair compares predictions at each of
    the first ten reference steps after joint training on 4,000 molecules
    using all SCF steps (blue circles) or the first five (teal diamonds).
    The vertical dashed line marks the training cutoff.
    \textbf{b}, Bars show total-energy MAE, mean relative density error,
    mean SCF iteration count and mean SCF time per molecule. All three
    models were trained on 4,000 molecules and evaluated on the same 50
    test molecules.
    We compare converged NeuralPFT solutions with valence-electron PBE
    references and M-OFDFT predictions with all-electron PBE references.
    Solid orange bars report M-OFDFT~\cite{mofdft} errors at the step minimizing
    $|E_i-E_{i-1}|$ and the cost of all 1,000 evaluations.
    The hatched bar shows the energy MAE for the same M-OFDFT model
    evaluated once at each fitted PBE reference density, without density
    optimization.
    All calculations were timed on an NVIDIA GeForce
    RTX 5060 Ti GPU. NeuralPFT timings include initialization from
    atomic MINAO densities, grid construction, free-space
    electrostatics with the Ewald split~\cite{sharmabeylkin} and all SCF iterations.
    The relative $L_1$ density error is
    $100\int |\hat n(\vr)-n_{\rm ref}(\vr)|\,\dd\vr/N_{\rm ref}$,
    with $N_{\rm ref}=N_\sigma$ for one spin channel in \textbf{a}
    and $N_{\rm ref}=N_e$ for the total density in \textbf{b}.
    Shading in \textbf{a} and error bars in \textbf{b} show pointwise
    95\% percentile confidence intervals from 10,000 paired bootstrap
    resamples of test molecules.
    See Methods, Secs.~\ref{sec:reference-scf} (reference trajectories),
    \ref{sec:sobolev} (Sobolev training), \ref{sec:scf-inference} (SCF
    inference), \ref{sec:datasets} (QM9 splits), \ref{sec:comparison-models}
    (M-OFDFT) and~\ref{sec:evaluation} (timings and uncertainties).}
  \label{fig:qm9-learning-curves}
\end{figure*}

An accurate fit to the KS eigenvalue sum need not reproduce
its functional derivative, the density.
In machine-learned
interatomic potentials, fitting forces alongside energies can
improve the force as well as energy predictions across conformations of a
molecule~\cite{christensengradients,schnet}.

In NeuralPFT, a single geometry supplies many pairs of values and
derivatives for Sobolev training~\cite{sobolev}. As the KS
potential changes during SCF, each diagonalization gives a
new eigenvalue sum and spin density at fixed nuclei.

We train KSFormer on PBE SCF trajectories of 500 to 4,000 closed-shell
QM9 molecules~\cite{qm9} with and without the Sobolev loss
(Eq.~\eqref{eq:loss}, Methods, Secs.~\ref{sec:sobolev}
and~\ref{sec:datasets}). We test each model on 6,986 steps
for 500 held-out molecules (Fig.~\ref{fig:qm9-learning-curves}\textbf{a}).

When we fit the scalar energy alone, increasing the training set eightfold
lowers its mean absolute error (MAE) from 6.08 to
2.02\,kcal\,mol$^{-1}$ per spin. The mean relative $L_1$ density
error stays near 14\%.

Sobolev training improves the eigenvalue sum at every
training-set size. At 4,000 molecules it lowers the density
error from 14.15\% to 0.78\% and the MAE in the sum from
2.02 to 1.36\,kcal\,mol$^{-1}$ per spin.
With the Sobolev loss, 2,000 molecules give nearly the same
MAE in the sum as 4,000 without it (2.10 versus
2.02\,kcal\,mol$^{-1}$ per spin).

So far PBE~\cite{pbe} has supplied every input potential and next, we probe the self-consistent inference performance with NeuralPFT. 
In a
self-consistent calculation, the density predicted by KSFormer
determines the Hartree and XC potentials at the next step.
To test how much of the reference trajectory is needed for
self-consistency, we train another model with density
supervision on just the first five steps
of the same 4,000 trajectories. This reduces the number of
training examples from 55,429 (Table~\ref{tab:training}) to 20,000.
For both models the largest errors in the first ten reference
steps occur at step three.
The model trained on the first
five steps extrapolates to the later steps, with the mean
density error falling from 0.89\% at step five to 0.86\% at step ten
(Fig.~\ref{fig:qm9-learning-curves}\textbf{a}).
This model sees no converged steps during training and must
find the self-consistent density as a fixed point of the SCF cycle.

Both models converge on the first attempt for all 50 molecules
in the self-consistency test (Fig.~\ref{fig:qm9-learning-curves}\textbf{b}) to below $10^{-4}$ relative density and $10^{-5}$ Ha total energy residuals.
Training on the full trajectories barely changes the mean
iteration count, from 9.96 to 9.82, or the time per molecule,
about 0.70\,s on a single RTX 5060 Ti
(Methods, Secs.~\ref{sec:scf-inference} and~\ref{sec:evaluation}).
It does improve the density to which the calculation converges.
The mean density error falls from 0.86\% to 0.61\% and the
total-energy MAE from 4.66 to 2.80\,kcal\,mol$^{-1}$.

The distinction between evaluating a functional and finding
the ground-state density is particularly pronounced for
M-OFDFT~\cite{mofdft}. We retrain this kinetic energy functional
on the same 4,000 molecules (Methods, Secs.~\ref{sec:datasets} and~\ref{sec:comparison-models}).
Evaluated at the fitted PBE densities of the 50 test molecules,
M-OFDFT gives a total-energy MAE of 4.62\,kcal\,mol$^{-1}$.
In 1,000 steps (141.7\,s per molecule), only three M-OFDFT
runs reach $|\Delta E|<10^{-5}$~Ha and none meets the $10^{-4}$
projected gradient tolerance (Eq.~\eqref{eq:mo-update}). At
minimum $|\Delta E|$, all 50 energies lie below PBE, by
364.7\,kcal\,mol$^{-1}$ on average, and the mean density error
is 7.34\%. The kinetic potential $\mu-v_s[\rho]$ in OF-DFT inverts
the KS map (Eq.~\eqref{eq:of-euler}). Trial densities need not
be noninteracting $v$-representable, so $v_s[\rho]$ may not
exist~\cite{yangayerswu}. In weakly responding modes, inversion
amplifies density errors and can destabilize minimization~\cite{ksfno}.
For STRUCTURES25, Remme \emph{et al.}~\cite{remme2025} reduced
QM9 convergence failures from 28\% to zero by training on
densities from perturbed potentials, however, the inverse map remains
ill-conditioned. 
NeuralPFT iterates the forward map
$v_s\mapsto \rho[v_s]$.
Even when trained on just the first five unconverged
steps of each SCF trajectory, it converges on the first attempt
for all 50 molecules at inference.

\subsection{Energy differences across spin and charge states}

Much of the total energy of a molecule is common to its
different charge and spin states. For the energy required to
remove an electron or flip a spin, what matters is how much
of the \emph{error} is common to the two states. We can test
this directly by changing the spin populations at fixed
nuclear positions.

We train a single NeuralPFT model on 4,096 electronic states,
combining closed-shell QM9 molecules, singlet and triplet
carbenes from QMspin~\cite{qmspin}, and neutral radicals and
their cations and anions from QM9star~\cite{qm9star}.
\begin{figure*}[!t]
  \centering
  \includegraphics[width=.96\linewidth]{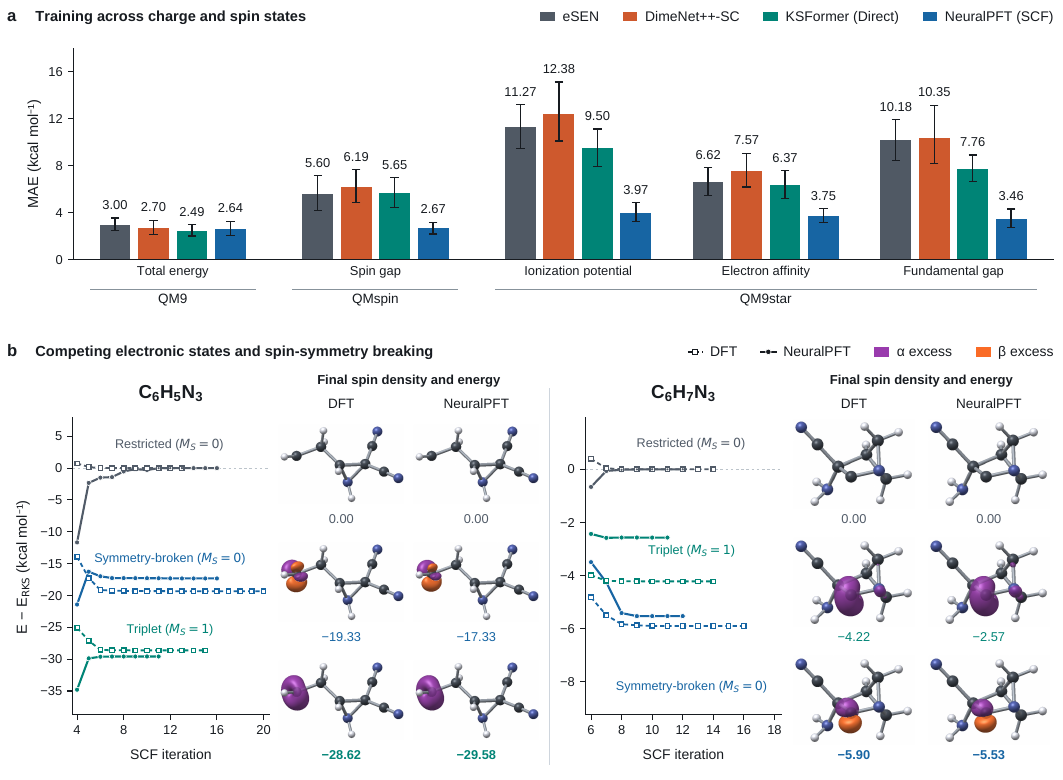}
  \caption[Energy errors and spin-symmetry breaking]{%
    \textbf{Energy errors and spin-symmetry breaking.}
    \textbf{a}, Mean absolute errors relative to PBE for four models
    trained on the same 4,096 electronic states across parent molecules from QM9~\cite{qm9}, QMSpin~\cite{qmspin} and QM9star~\cite{qm9star} datasets. 
    KSFormer (Direct)
    predicts the total energy from the initial spin KS potentials in one pass. eSEN~\cite{esen} and DimeNet++-SC~\cite{dimenet} predict the ground state energy of a molecule from its geometry and input spin, charge states.
    The spin gap is the restricted
    singlet energy minus the triplet energy. The fundamental gap is the
    ionization potential minus the electron affinity.
    We tested 100 held-out families per dataset. NeuralPFT did not
    converge for three cations, leaving 97 families for the paired
    comparisons of ionization potentials and fundamental gaps.
    Error bars show 95\% percentile confidence intervals from
    20,000 bootstrap resamples of families, paired across models.
    \textbf{b}, Self-consistent field (SCF) trajectories at the
    triplet-optimized geometries of $\mathrm{C_6H_5N_3}$ (QMspin 113121, left) and $\mathrm{C_6H_7N_3}$
    (QMspin 065542, right). The plots start at iterations four and six,
    respectively, to resolve the energy separations near convergence.
    Neither molecule was used for training or validation.
    PBE Kohn--Sham energies (open squares) and NeuralPFT
    total-energy estimates from Eq.~\eqref{eq:stationary} (filled circles)
    are relative to each method's converged restricted energy, $E_{\rm RKS}$.
    At $M_S=0$ we either
    constrained the spin densities to be equal or let them relax
    independently after opposite perturbations at the carbene carbon (symmetry breaking).
    The triplet has $M_S=1$. Purple and orange surfaces show
    $\rho_\alpha-\rho_\beta$ at $+0.026$ and $-0.026$ electrons per bohr$^3$,
    respectively. Values below the structures give the converged
    $\Delta E$ in kcal\,mol$^{-1}$. Bold type marks the lowest energy
    among the three self-consistent solutions for each method.
    See Methods, Secs.~\ref{sec:scf-inference} (SCF iterations),
    \ref{sec:datasets} (data splits and spin initialization),
    \ref{sec:comparison-models} (direct models) and~\ref{sec:evaluation}
    (energy differences and uncertainties).}
  \label{fig:mixed-pbe}
\end{figure*}%
We hold out 100 molecular families from each dataset
(Methods, Sec.~\ref{sec:datasets}). At each carbene geometry
we compute the vertical gap between the restricted singlet
and the triplet. For each radical we
remove or add an electron to obtain the ionization potential
$I_{\rm v}$ and electron affinity $A_{\rm v}$. Their difference
gives the fundamental gap,
\[
 E_{\rm gap}=I_{\rm v}-A_{\rm v}=E_{+}+E_{-}-2E_0,
\]
where $E_+$, $E_-$ and $E_0$ are the total energies of the
cation, anion and neutral radical at the radical geometry.
Thus we can compute the fundamental gap without access to a
single occupied or unoccupied orbital energy.

On the same 4,096 training states we fit eSEN~\cite{esen},
DimeNet++-SC~\cite{dimenet,spooky} and KSFormer (Direct)
to the converged PBE total energies.
The last model uses the same encoder as NeuralPFT but predicts
the energy in one pass from the initial KS spin potential
(Methods, Secs.~\ref{sec:ksformer-implementation}
and~\ref{sec:comparison-models}).
NeuralPFT learns from the
eigenvalue sums and spin densities at all reference SCF
steps. 
None of the four models is fitted to energy differences.

\begin{figure*}[!t]
  \centering
  \includegraphics[width=.96\linewidth]{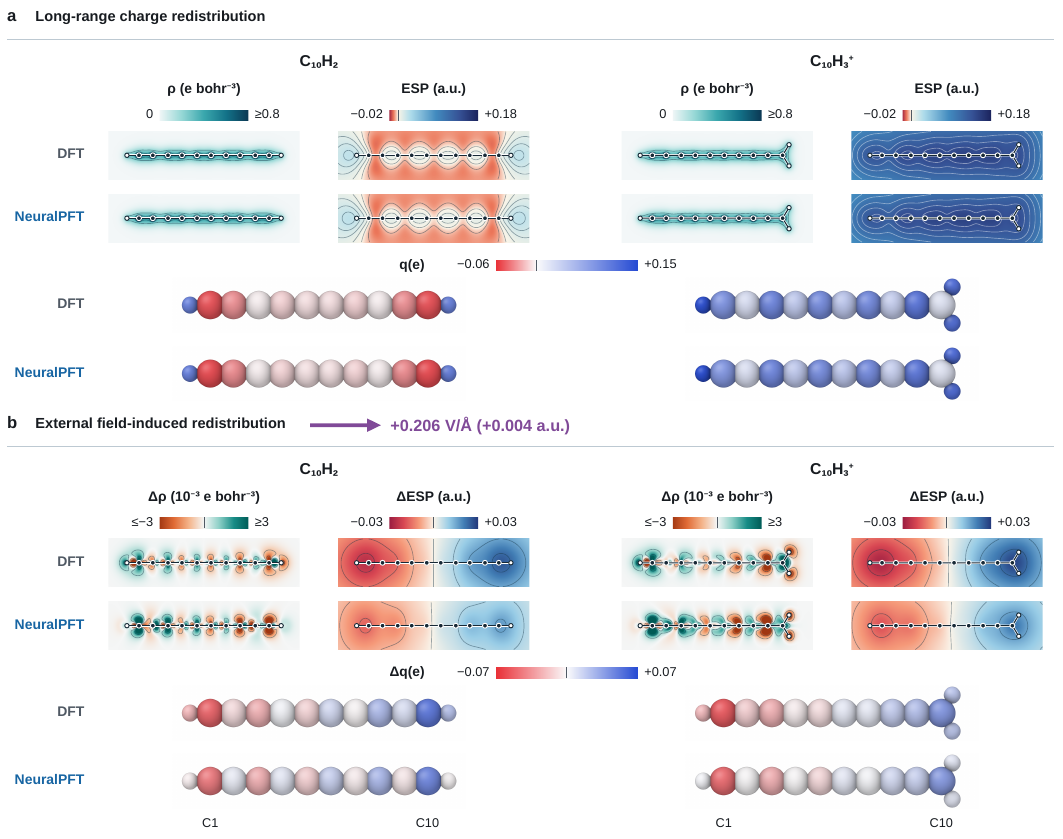}
  \caption[Non-local electronic redistribution in carbon chains]{%
    \textbf{Non-local electronic redistribution in carbon chains.}
    \textbf{a}, Zero-field electron density $\rho$, molecular electrostatic
    potential (ESP) and Hirshfeld charges in units of $e$ computed with
    PBE and NeuralPFT for the two isoelectronic chains studied by
    Ko \emph{et al.}~\cite{chargemlip}. Each geometry was optimized
    here at the PBE/$\sigma$TZHF level~\cite{pbe,sigmatzhf}.
    Both methods predict an increase in charge at C1
    after protonation at C10 and structural relaxation.
    \textbf{b}, Changes from each method's zero-field prediction at fixed
    nuclei under a field of $+0.206$\,V/\AA{} ($+0.004$~a.u.) directed from C1 to C10.
    Teal and orange in $\Delta\rho$ indicate electron accumulation and
    depletion, respectively. Negative $\Delta q$ indicates electron gain.
    Density maps show the molecular plane. ESP maps show a parallel plane
    3 bohr above it and exclude the applied potential. The PBE ESP uses
    a charge-conserving Coulomb fit. Each map spans $32\times8$ bohr.
    In the maps, filled and open circles mark carbon and hydrogen,
    respectively. In the charge diagrams, larger spheres represent
    carbon and smaller spheres represent hydrogen. Carbon labels beneath \textbf{b} apply to both panels.
    Density colours saturate at the indicated limits.
    See Methods, Secs.~\ref{sec:datasets} (geometries)
    and~\ref{sec:evaluation} (charge analysis).}
  \label{fig:carbon-chains}
\end{figure*}

NeuralPFT converges for 597 of the 600 test states. In every
converged case, the self-consistent density is closer to the PBE
density than the first prediction at the KS potential of the
atomic density guess.
The mean relative $L_1$ error falls from 9.08\% to 0.91\%.
Cations have the largest remaining mean error (1.19\%) and
account for all three failures to converge. The mean time per
converged state is 1.03\,s on the same GPU, including retries
(Methods, Sec.~\ref{sec:evaluation}).

On the held-out QM9 molecules, the four models give similar
total-energy MAEs. These are 2.49, 2.64, 2.70 and
3.00\,kcal\,mol$^{-1}$ for KSFormer (Direct), NeuralPFT,
DimeNet++-SC and eSEN, respectively
(Fig.~\ref{fig:mixed-pbe}\textbf{a}).

NeuralPFT gives the smallest error for all four energy
differences. Its MAEs for the singlet--triplet gap, ionization
potential, electron affinity and fundamental gap are 2.67,
3.97, 3.75 and 3.46\,kcal\,mol$^{-1}$, respectively,
41--58\% below the best direct model for each property.
The largest reduction is for the ionization potential, for which
KSFormer (Direct) gives 9.50\,kcal\,mol$^{-1}$. For the fundamental
gap, KSFormer (Direct), eSEN and DimeNet++-SC give 7.76, 10.18
and 10.35\,kcal\,mol$^{-1}$. Relative to KSFormer (Direct), the
reduction in the fundamental-gap MAE is 4.30\,kcal\,mol$^{-1}$
with a paired 95\% bootstrap interval of 3.02--5.58\,kcal\,mol$^{-1}$
over the 97 radicals
for which all three charge states converged
(Methods, Sec.~\ref{sec:evaluation}).

The carbenes illustrate how errors cancel. Denote the
errors in the restricted singlet and triplet energies of a
given carbene by $\delta E_{\rm S}$ and $\delta E_{\rm T}$.
The error in its spin gap is $\delta E_{\rm S}-\delta E_{\rm T}$.
For the 100 test carbenes, the singlet and triplet MAEs are
11.62 and 12.85\,kcal\,mol$^{-1}$ with NeuralPFT, more than twice
the 4.38 and 4.90\,kcal\,mol$^{-1}$ obtained with KSFormer
(Direct). Yet $\delta E_{\rm S}$ and $\delta E_{\rm T}$ have
the same sign for 86 of the 100 carbenes with NeuralPFT and
are strongly correlated across molecules (Spearman $r_s=0.94$).
For KSFormer (Direct) the corresponding figures are 61 carbenes
and $r_s=0.22$. Much of the NeuralPFT error thus cancels on
taking the difference since it finds the variational minimum energy for the functional it has learned through the self-consistent cycle.
Despite the larger errors in both
states, the spin-gap MAE falls from 5.65 to less than half at
2.67\,kcal\,mol$^{-1}$.

\begin{figure*}[!t]
  \centering
  \includegraphics[width=.96\linewidth]{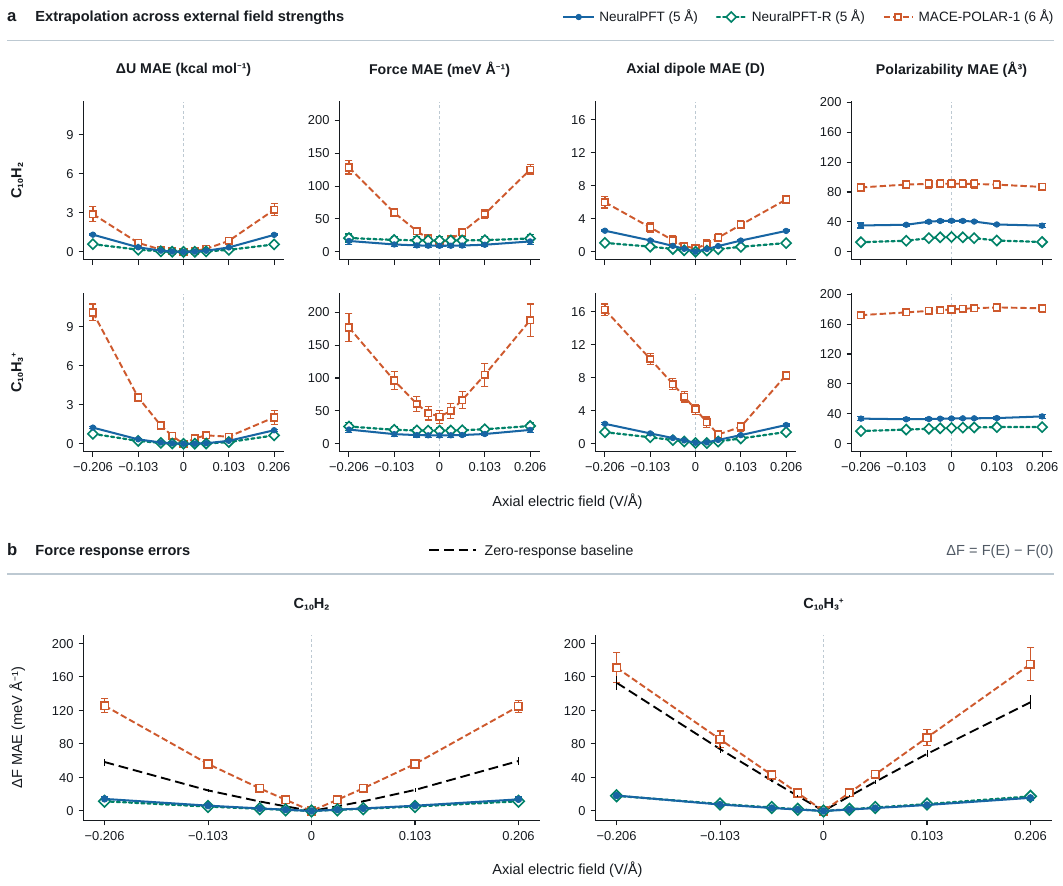}
  \caption[Extrapolation to external electric fields]{%
    \textbf{Extrapolation to external electric fields.}
    NeuralPFT and MACE-POLAR-1~\cite{macepolar}
    were trained on the same 2,000 zero-field geometries, 1,000 per chain.
    NeuralPFT-R is NeuralPFT fine-tuned on density changes between
    neighbouring SCF steps of the same zero-field trajectories.
    The neighbour cutoffs are 5~\AA{} for KSFormer attention layers
    and 6~\AA{} for MACE-POLAR-1 interaction layers.
    We sweep from zero-field in each direction, starting each NeuralPFT
    calculation from the previous converged density.
    Points show mean absolute errors (MAEs) relative to
    PBE/$\sigma$TZHF~\cite{pbe,sigmatzhf}.
    For each field and observable,
    we compare all methods on the same geometries, requiring all
    relevant NeuralPFT SCFs to converge.
    Each point uses 25 geometries except for $\mathrm{C}_{10}\mathrm{H}_2$,
    where polarizabilities use 17 at $-0.206$\,V/\AA{} ($-0.004$~a.u.)
    and 20 at $+0.206$\,V/\AA{} ($+0.004$~a.u.),
    and other observables use 24 at $+0.206$\,V/\AA{}.
    Error bars show one sample standard deviation across geometries.
    Positive fields point from C1 to C10.
    \textbf{a}, Each method's energy change
    $\Delta U=U(\mathbf E)-U(\mathbf 0)$ is relative to its own
    zero-field energy at fixed nuclei. 
    Each NeuralPFT model uses its zero-field Hellmann--Feynman force minus
    $\nabla_{\vR}\Delta U$ at fixed Cartesian field.
    Dipoles for PBE and both NeuralPFT models include nuclear and electronic contributions.
    MACE-POLAR-1 uses energy derivatives for forces and dipoles.
    Longitudinal polarizabilities use central second energy differences
    with a field step of $0.0514$\,V/\AA{} ($0.001$~a.u.).
    \textbf{b}, Errors in the field-induced force change.
    We subtract each method's zero-field forces before computing
    errors. The black dashed line shows the MAE for a prediction of
    zero force change across applied fields, equal to the mean absolute change in the PBE
    forces. In both panels, we average absolute errors over the
    $3N_{\rm at}$ Cartesian force components within each geometry.
    See Methods, Secs.~\ref{sec:response-training} (NeuralPFT-R),
    \ref{sec:forces} (forces and field response),
    \ref{sec:datasets} (training data), \ref{sec:comparison-models}
    (MACE-POLAR-1) and~\ref{sec:evaluation} (field sweeps and error
    estimates).}
  \label{fig:field-response}
\end{figure*}

For the spin gaps above we constrained the two spin densities
to be equal in the singlet. At $M_S=0$ only their integrals
need be equal~\cite{perdewsymmetry}.
Next, we test whether NeuralPFT can sustain a
broken-symmetry solution even though all 2,844 $M_S=0$ training
trajectories were spin-restricted.
Since the same network acts on both spins, equal initial
spin densities remain equal throughout the SCF cycle.
We therefore repeat the calculation for two carbenes with
opposite perturbations to the two initial spin densities on the
carbene carbon. 
This leaves the initial total density and
both spin populations unchanged
(Eq.~\eqref{eq:spin-start}, Methods, Sec.~\ref{sec:datasets}).
Upon relaxing the two spin densities independently, both
PBE and NeuralPFT converge to a lower-energy solution with
finite local spin density (Fig.~\ref{fig:mixed-pbe}\textbf{b}).

In $\mathrm{C_6H_5N_3}$, breaking spin symmetry lowers the energy
by 19.33\,kcal\,mol$^{-1}$ in PBE and 17.33\,kcal\,mol$^{-1}$
in NeuralPFT. The triplet lies a further 9.29 and
12.26\,kcal\,mol$^{-1}$ lower, respectively.
In $\mathrm{C_6H_7N_3}$ the ordering reverses. The broken-symmetry
solution lies below the triplet by 1.68\,kcal\,mol$^{-1}$ in
PBE and 2.96\,kcal\,mol$^{-1}$ in NeuralPFT.
For both broken-symmetry solutions the normalized $L_2$
overlap of the self-consistent PBE and NeuralPFT spin densities
$\rho_\alpha-\rho_\beta$ is 0.995. NeuralPFT thus recovers both
the reversal in ordering and the spatial distribution of
the spin density in these two carbenes.

\subsection{Charge redistribution and response to electric fields}

Protonating one end of a carbon chain adds a nuclear charge
without adding an electron. How much of the resulting positive
charge appears at the other end? Following Ko and
co-workers~\cite{chargemlip,kodata}, we consider the
isoelectronic chains $\mathrm{C}_{10}\mathrm H_2$ and
$\mathrm{C}_{10}\mathrm H_3^+$. We train an all-electron
NeuralPFT model on 1,000 zero-field molecular dynamics
geometries per chain from their dataset,
including the electronic forces in the loss
(Eq.~\eqref{eq:training-force}, Methods, Sec.~\ref{sec:datasets}).

For the chains we reduce the KSFormer attention cutoff from
7 to 5~\AA{}. Each Hartree update directly couples the terminal
carbons, about 11.5~\AA{} apart in both relaxed chains
(Sec.~\ref{sec:self-consistency}).

At the PBE equilibrium geometries, protonation at C10 reverses
the sign of the Hirshfeld charge~\cite{hirshfeld} at C1
(Fig.~\ref{fig:carbon-chains}\textbf{a}). It changes from
$-0.049$ to $+0.085\,e$ in PBE and from $-0.051$ to $+0.082\,e$
in NeuralPFT, increases of $0.134\,e$ and $0.133\,e$, respectively.
This comparison includes the effect of structural relaxation.

To isolate the electronic response, we hold the nuclei fixed and
apply a field of $+0.206$\,V/\AA{} from C1 to C10
(Fig.~\ref{fig:carbon-chains}\textbf{b}). Since the SCF cycle can
start from any trial density, we use field continuation to
accelerate convergence. Starting at zero field, we use the
converged density at each field to initialize the next
NeuralPFT SCF calculation. Electrons accumulate
at C1, decreasing its charge by $0.051\,e$ in the neutral
chain and $0.054\,e$ in the cation in PBE. NeuralPFT gives
$0.043\,e$ and $0.048\,e$, respectively.
The agreement is less complete at the terminal hydrogens
of the neutral chain. PBE predicts opposite charge changes
of $-0.022\,e$ at the C1 end and $+0.021\,e$ at the C10 end,
whereas NeuralPFT predicts a decrease of $0.003\,e$ and
$0.001\,e$, respectively.

An applied field adds $\mathbf E\cdot\vr$ to the KS potential.
As the density responds, the Hartree and XC potentials change
and the electrons screen the field. We compare NeuralPFT with
MACE-POLAR-1~\cite{macepolar} trained from scratch on energies and forces for
the same 2,000 zero-field geometries (Methods,
Sec.~\ref{sec:comparison-models}). MACE-POLAR-1 combines a
6~\AA{} local interaction cutoff with two long-range electrostatic
updates. Neither model was trained
on finite fields, dipoles or polarizabilities.

We compare both models on the same converged cases for each
observable.
Across 50 test geometries and eight nonzero fields, NeuralPFT
reduces the MAE in the field-induced energy change from 1.72
to 0.41\,kcal\,mol$^{-1}$, in the axial dipole from 4.80 to
1.17~D and in the longitudinal polarizability from 135.6 to
36.2~\AA$^3$ (Fig.~\ref{fig:field-response}\textbf{a}).
The first two comparisons use 399 geometry--field pairs and
the third uses 387.

On the neutral
chain at $\pm0.206$\,V/\AA{}, SCF failures in NeuralPFT prevented evaluation
of the energy curvature (Eq.~\eqref{eq:field-observables}) for polarizabilities in
13 of 50 cases. 
With stronger damping and a higher iteration
limit we recovered all 13 polarizabilities, of which 12 were
negative. Every recovered value had a larger absolute error
than any of the other 37. The MAE was 185.2~\AA$^3$ for the
13 recovered values and 35.2~\AA$^3$ for the other 37.
In this test, SCF failure flagged unreliable predictions
without requiring reference data. A direct energy model
offers no analogous SCF convergence check.

At zero field the force MAEs are 27.5 and
11.0\,meV\,\AA$^{-1}$ per Cartesian component for MACE-POLAR-1
and NeuralPFT, respectively. Across the nonzero fields the
corresponding MAEs are 78.7 and 13.6\,meV\,\AA$^{-1}$.
At finite field, NeuralPFT uses
the zero-field Hellmann--Feynman force minus the nuclear
gradient of the field-induced energy change
(Eq.~\eqref{eq:field-force}). To isolate the response we
subtract each method's zero-field forces from its forces at
each applied field. The resulting MAEs are 68.2
and 6.82\,meV\,\AA$^{-1}$
(Fig.~\ref{fig:field-response}\textbf{b}). Excluding the eight
geometries used to develop the force estimator gives 68.39 and
6.86\,meV\,\AA$^{-1}$ (Methods, Secs.~\ref{sec:forces}
and~\ref{sec:evaluation}). Predicting no change gives
45.8\,meV\,\AA$^{-1}$ over the 399 matched pairs. For each chain at
every nonzero field, the MAE falls below this baseline for
NeuralPFT and exceeds it for MACE-POLAR-1.

NeuralPFT underestimates the longitudinal polarizability
for all 387 matched geometry--field pairs. 
Next, we probe whether the response can be improved using information already present in the
zero-field SCF trajectories. 
Even in the absence of an
applied field, the KS potential changes as the SCF cycle
converges. Each trajectory thus shows how the electron
density responds to changes in the KS potential (Sec.~\ref{sec:response-theory}).

We therefore fine-tune NeuralPFT on the same 2,000
trajectories. In addition to fitting the density at each
step, we fit the change in density between neighbouring
steps (Methods, Sec.~\ref{sec:response-training}).
We call the resulting model NeuralPFT-R. In this way we
can learn the KS response without computing Hessians or
performing additional reference calculations. The screened
response to an applied field then emerges from the SCF cycle.

NeuralPFT-R reduces the finite-field MAEs in both the
longitudinal polarizability and the axial dipole by 48\%
relative to NeuralPFT (Fig.~\ref{fig:field-response}\textbf{a}).
The polarizability error decreases on all 387 matched pairs,
with the MAE falling from 36.2 to 18.7~\AA$^3$.
The dipole MAE falls from 1.17 to 0.61~D and the MAE in
the field-induced energy change from 0.41 to
0.22\,kcal\,mol$^{-1}$. 
All 750 NeuralPFT-R SCF calculations
converge on the initial sweep.

The force MAE increases from 11.0 to
18.6\,meV\,\AA$^{-1}$ at zero field and from 13.6 to
20.3\,meV\,\AA$^{-1}$ at finite fields. 
The MAE in the
field-induced force change, however, decreases slightly from
6.82 to 6.61\,meV\,\AA$^{-1}$
(Fig.~\ref{fig:field-response}\textbf{b}).
With better tuning of the loss function in Sec.~\ref{sec:response-training}, and training of the model from scratch with the response loss, we expect further improvements to be possible.

\section{Conclusions}

We have developed neural potential functional theory (NeuralPFT)
for orbital-free, spin-polarized Kohn--Sham calculations.
An equivariant transformer, KSFormer, learns the sum of occupied
KS eigenvalues as a functional of the spin potentials. Its
functional derivatives give the spin densities at each SCF
step. Adding the Hartree and XC double-counting corrections
and the nuclear repulsion to this sum gives a total-energy
functional that is stationary at self-consistency. This
variational formulation dispenses with the final
diagonalization used in NeuralSCF~\cite{neuralscf}
and KS-FNO~\cite{ksfno}.

A conventional machine-learned interatomic potential (MLIP)
acts as a force field. It treats electrons implicitly through
a learned Born--Oppenheimer surface whose negative gradient
gives the forces~\cite{christensengradients,schnet}.
NeuralPFT is the ML analogue of an \emph{ab initio} electronic
structure calculation. We learn the energy and density of
noninteracting electrons in a given KS potential and resolve
the redistribution of charge and spin self-consistently,
even at fixed nuclei.

Each SCF step at a single geometry supplies a new value
and derivative of the functional for training.
Even when trained on just the first five unconverged steps
of each of 4,000 QM9 trajectories, NeuralPFT converges on
the first attempt for all 50 test molecules in about ten
iterations on average. Training on the full trajectories
reduces the mean density error from 0.86\% to 0.61\%.
With M-OFDFT~\cite{mofdft} trained on the same molecules,
none of the 50 minimizations reaches the projected gradient
tolerance in 1,000 steps.

Across closed- and open-shell molecules, NeuralPFT reduces
the errors in spin gaps, ionization potentials, electron
affinities and fundamental gaps by 41--58\% relative to the
best direct model for each property. In carbenes, the errors
in the singlet and triplet energies are strongly correlated
and largely cancel in the spin gap. NeuralPFT also recovers
broken-symmetry solutions although all $M_S=0$ training
trajectories were spin-restricted.

Protonating one end of a ten-carbon chain and relaxing the
geometry increases the Hirshfeld charge on the opposite
terminal carbon by $0.133\,e$ in NeuralPFT and $0.134\,e$ in PBE.
Across eight nonzero electric fields, NeuralPFT gives
73--90\% lower mean absolute errors in field-induced energy
and force changes, dipole moments and polarizabilities than
MACE-POLAR-1~\cite{macepolar} trained on the same zero-field
geometries.
The second derivative of the eigenvalue sum gives the
static KS response, which together with the Hartree and XC
kernels would yield polarizabilities directly at zero field.
KSFormer uses local attention, while the self-consistent Hartree
updates transmit changes in density across the entire molecule.
Reusing the density as the field changes can accelerate SCF
convergence. On the neutral chain, nonconvergence flagged
the largest polarizability errors at the strongest fields.

NeuralPFT cannot yet treat conventional hybrids, which
require the orbital-dependent, nonlocal Fock exchange
operator. One route to orbital-free hybrids is to learn
the exact-exchange energy as a functional of the spin
densities. Its functional derivatives would give local
exchange potentials for use at each SCF step.
This, along with an implementation for solids, will be done in upcoming works.

\section*{Acknowledgements}

DK and MN were supported by the U.S. Department of Energy, Office of
Science, Office of Basic Energy Sciences, Fuels from Sunlight Hub under
Award Number DE-SC0021266. SS was partly supported by NSF grant 2513474.
The computations presented here were conducted in the Resnick High
Performance Computing Center, a facility supported by Resnick
Sustainability Institute at the California Institute of Technology.
The authors acknowledge the use of OpenAI Codex (GPT-6) for
assistance with software development, data analysis and
manuscript preparation.

\section*{Code availability}

\begingroup
\urlstyle{same}
Code for generating spin-resolved KS-DFT training trajectories is
available at \mbox{\url{https://github.com/dkhan42/scf-traces}}.
Code for NeuralPFT training, evaluation and
self-consistent inference is available at
\mbox{\url{https://github.com/dkhan42/neuralpft}}.
Alongside the local KSFormer model used throughout this manuscript, the repository also provides implementations of non-local variants with global and multiscale attention.
\par\endgroup

\bibliographystyle{apsrev4-2}
\bibliography{references}

\clearpage
\appendix
\renewcommand{\thesubsection}{\thesection.\arabic{subsection}}
\section{Methods}
\label{sec:methods}

\subsection{Reference Kohn--Sham trajectories and density fitting}
\label{sec:reference-scf}

NeuralPFT requires the density in the KS potential of
each SCF step, starting with the initial guess. At fixed
geometry, step $k$ supplies one training pair per occupied
spin channel $\sigma$ with $N_\sigma$ electrons,
\begin{equation}
 \left(\mathbf m_\sigma^{(k)},N_\sigma\right)
 \longmapsto
 \left(\mathcal E_\sigma^{(k)},\mathbf c_\sigma^{{\rm ref},(k)}\right).
 \label{eq:training-pair}
\end{equation}
Here $\mathbf m_\sigma^{(k)}$ contains the moments of the spin
KS potential generated by the \emph{input} densities
(Sec.~\ref{sec:gauge}). 
The targets are the occupied
eigenvalue sum $\mathcal E_\sigma^{(k)}$ and the coefficients
$\mathbf c_\sigma^{{\rm ref},(k)}$ of the \emph{output} spin
density in that potential (Eq.~\eqref{eq:density}).
The same model acts on each spin channel independently. At
inference we batch the two channels for unrestricted calculations
and evaluate just one for restricted calculations.

\paragraph{Training data.}
The reference PBE~\cite{pbe} calculations were performed
with GPU4PySCF for the pseudopotential systems and PySCF
for the all-electron chains~\cite{pyscf,gpu4pyscf}. As in
NeuralSCF~\cite{neuralscf}, a callback records the input
density matrix at each iteration. The orbitals used to
advance the SCF cycle can correspond to a DIIS extrapolation
of several KS matrices~\cite{diis,pulaydiis}. For
the training pairs, PySCF or GPU4PySCF separately
diagonalizes the unextrapolated KS matrix at each recorded
density. Both targets then correspond to the potential
in Eq.~\eqref{eq:training-pair}. For restricted solutions
the two spins share the density and eigenvalue sum equally.

\paragraph{Density-fitting.}
The potential and density share an auxiliary atom-centred Gaussian
basis~\cite{grisafi}. 
A function
$i=(A,\alpha,\ell,m)$ on atom $A$ at $\vR_A$ has exponent
$\alpha$, angular momentum $\ell$ and component $m$,
\begin{equation}
  g_i(\vr)=\mathcal N_i r_A^\ell e^{-\alpha r_A^2}
      Y_{\ell m}(\widehat{\vr}_A),\qquad \ell\leq4 ,
  \label{eq:potential-moments}
\end{equation}
where $\vr_A=\vr-\vR_A$, $r_A=|\vr_A|$,
$\widehat{\vr}_A=\vr_A/r_A$ and $Y_{\ell m}$ is a real
spherical harmonic. The factor $\mathcal N_i$ gives unit $L_2$ norm.
PySCF's \texttt{aug\_etb}~\cite{pyscf} generates uncontracted
even-tempered shells from 6-31G(2df,p)~\cite{g631} with
exponent ratio 2.5. For each element and $\ell$ we add one
diffuse shell of exponent $\alpha_{\min}/2.5$, where
$\alpha_{\min}$ is the smallest exponent in the set.

Suppressing $k$, let $\rho_\sigma^{\rm AO}$ denote the output spin density in
the atomic orbital (AO) basis and $q_i=\int g_i(\vr)\,\dd\vr$.
The best fit in the $L_2$ norm at fixed spin population
$N_\sigma$ is given by
\begin{equation}
  \begin{aligned}
    \rho_\sigma^{\rm out,ref}&=\sum_i c_{i\sigma}^{\rm ref}g_i,\\
    \mathbf c_\sigma^{\rm ref}
      &=\underset{\mathbf q^\mathsf T\mathbf c=N_\sigma}
        {\operatorname{arg\,min}}\int\!
        \left|\rho_\sigma^{\rm AO}-\sum_i c_i g_i\right|^2\dd\vr ,
  \end{aligned}
  \label{eq:fit-density}
\end{equation}
where $\mathbf q=(q_i)_i$. The normal equations
involve the Gaussian overlap matrix $\mathbf S$ with entries
$S_{ij}=\inner{g_i}{g_j}$ and the projections
$\inner{g_i}{\rho_\sigma^{\rm AO}}$, available from analytic
three-centre overlap integrals.

A small integrated density error can still give a large
force error owing to the $1/r_A^2$ dependence of the force
kernel. For the all-electron chains we additionally require
that the fit preserve the electronic field $\mathbf D_A[\rho]$
due to a number density $\rho$ at every
nucleus~\cite{feynman,sigmatzhf},
\begin{equation}
  \begin{aligned}
    \mathbf D_A[\rho]&=\int \rho(\vr)
        \frac{\vr-\vR_A}{|\vr-\vR_A|^3}\,\dd\vr,\\
    \mathbf D_A[\rho_\sigma^{\rm out,ref}]
       &=\mathbf D_A[\rho_\sigma^{\rm AO}].
  \end{aligned}
  \label{eq:fit-field}
\end{equation}
The correction of minimum $L_2$ norm is determined in the
charge-neutral subspace $\mathbf q^\mathsf T\delta\mathbf c=0$.
A relative cutoff of $10^{-12}$ on the overlap eigenvalues
and the singular values of the field matrix excludes nearly
dependent directions.

\subsection{Potential moments and conservation of electron number}
\label{sec:gauge}

The potential enters NeuralPFT through its moments in the auxiliary Gaussian basis
$m_{i\sigma}=\inner{g_i}{v_{s,\sigma}}$. 
For a density
$\rho_\sigma=\sum_i c_{i\sigma}g_i$ in the same basis,
$\inner{v_{s,\sigma}}{\rho_\sigma}=\mathbf m_\sigma^\mathsf T
\mathbf c_\sigma$. Thus the derivative of the eigenvalue
sum with respect to a moment gives the corresponding density
coefficient directly (Eq.~\eqref{eq:scf-moments}).

For the training pairs in Eq.~\eqref{eq:training-pair}, the
local pseudopotential is integrated on the reference grid.
For bare nuclei the corresponding integrals are analytic.
The Hartree moments follow from the Coulomb fit in the
reference calculation. The PBE contribution is evaluated
in the weak form of Eq.~\eqref{eq:scf-weak}~\cite{pople}
on the reference grid. Section~\ref{sec:scf-inference}
describes the construction of these same moments during
NeuralPFT inference.

\paragraph{Gauge fixing.}
Adding a constant $a$ to $v_{s,\sigma}$ shifts the eigenvalue
sum by $N_\sigma a$ and leaves the orbitals unchanged. Since
this adds $a\mathbf q$ to $\mathbf m_\sigma$, the projection
along $\mathbf q$ separates the potential offset
$\bar v_{s,\sigma}$ from the centred moments
$\widetilde{\mathbf m}_\sigma$,
\begin{equation}
  \bar v_{s,\sigma}
      =\frac{\mathbf q^\mathsf T\mathbf m_\sigma}
              {\mathbf q^\mathsf T\mathbf q},\qquad
  \widetilde{\mathbf m}_\sigma
      =\mathbf m_\sigma-\bar v_{s,\sigma}\mathbf q .
  \label{eq:moment-gauge}
\end{equation}
Only the centred moments $\widetilde{\mathbf m}_\sigma$ enter KSFormer.
The contribution
of the offset to the eigenvalue sum is known analytically and added back at readout (Sec.~\ref{sec:ksformer-implementation}).

\paragraph{Atomic densities.}
Much of the density can be described by a superposition of
atomic densities (SAD)~\cite{vanlenthe2006}.
A term linear in the potential
moments supplies this density by differentiation. Let
$\mathbf p_Z$ be the coefficients obtained by fitting half
the spherical density of neutral atom $Z$ from minimal
atomic orbitals (MINAO)~\cite{knizia2013} to the $s$ Gaussians.
For a neutral molecule with $N_0$ electrons this gives $N_0/2$
electrons per spin. Scaling the SAD to $N_\sigma$ gives
\begin{equation}
  \begin{aligned}
    B_\sigma^{\rm SAD}
      &=\frac{2N_\sigma}{N_0}\sum_A
        (b_{Z_A}+\mathbf p_{Z_A}^\mathsf T
                      \widetilde{\mathbf m}_{A\sigma}^{\,s}),\\
    \mathcal E_{\theta,\sigma}
      &= B_\sigma^{\rm SAD}+\sum_A e_{A\sigma}^\theta
                         +N_\sigma\bar v_{s,\sigma}.
  \end{aligned}
  \label{eq:centered-spin-energy}
\end{equation}
Here $N_0$ counts valence electrons for pseudopotentials and
$\widetilde{\mathbf m}_{A\sigma}^{\,s}$ contains the centred
$s$ moments on atom $A$ of atomic number $Z_A$.
The offsets $b_Z$ are fitted once by least squares to the
training eigenvalue sums after subtracting the linear and
gauge terms. KSFormer with parameters $\theta$ supplies
the atomic corrections $e_{A\sigma}^\theta$.

Only the last term in Eq.~\eqref{eq:centered-spin-energy}
depends on the potential zero. Differentiating with respect
to $a$ therefore gives
\begin{equation}
  \begin{gathered}
    \mathcal E_{\theta,\sigma}(\mathbf m_\sigma+a\mathbf q)
      =\mathcal E_{\theta,\sigma}(\mathbf m_\sigma)+N_\sigma a\\
    \Longrightarrow\quad
    \int\widehat{\rho}_\sigma(\vr)\,\dd\vr
      =\mathbf q^\mathsf T\mathbf c_\sigma^{\rm out}=N_\sigma .
  \end{gathered}
  \label{eq:gauge}
\end{equation}
The learned density correction integrates to zero in each
spin channel, even far from self-consistency. Empty channels
contribute zero energy and density.

\subsection{Sobolev training}
\label{sec:sobolev}

The two targets of Eq.~\eqref{eq:training-pair} give the
value and first derivative of the same functional.
The Sobolev loss~\cite{sobolev} in Eq.~\eqref{eq:loss} can
therefore be minimized over individual SCF steps without
differentiating through the trajectory.

\paragraph{Loss function.}
The two terms in the loss are the absolute error in the
spin eigenvalue sum in the reference gauge and the integrated
squared error in the spin density, with weights
$\lambda_{\mathcal E}$ and $\lambda_{\rho}$, respectively.
The density error can be evaluated analytically from the
coefficient error $\Delta\mathbf c_\sigma$ and the overlap
matrix $\mathbf S$ of Sec.~\ref{sec:reference-scf},
\begin{equation}
  \begin{aligned}
    \Delta\mathbf c_\sigma
      &=\nabla_{\mathbf m_\sigma}\mathcal E_{\theta,\sigma}
            -\mathbf c_\sigma^{\rm ref},\\
    \int|\widehat{\rho}_\sigma-\rho_\sigma^{\rm out,ref}|^2\,\dd\vr
      &=\Delta\mathbf c_\sigma^\mathsf T
        \mathbf S\,\Delta\mathbf c_\sigma .
  \end{aligned}
  \label{eq:density-loss}
\end{equation}
Differentiation with respect to the original moments
includes both terms in Eq.~\eqref{eq:moment-gauge}. For
training on the density, PyTorch~\cite{torch} also evaluates
the mixed derivative with respect to $\mathbf m_\sigma$ and
$\theta$. 
The loss is averaged over occupied spins within
each SCF step and then equally over steps.

\paragraph{Electronic force loss.}
At each SCF step $k$, the electronic force target on nucleus
$A$ is its charge $Z_A$ times the field at $\vR_A$ due to the
reference output density at that step. The density fit
preserves this field (Eq.~\eqref{eq:fit-field}). The matrix
$\mathbf D_A$ with columns $\mathbf D_A[g_i]$ is fixed
throughout the trajectory, so the target and its prediction
error follow directly from the coefficients in
Eqs.~\eqref{eq:training-pair} and~\eqref{eq:density-loss},
\begin{equation}
  \begin{aligned}
    \mathbf F_{A,\rm ref}^{{\rm el},(k)}
      &=Z_A\mathbf D_A\sum_\sigma\mathbf c_\sigma^{{\rm ref},(k)},\\
    \Delta\mathbf F_A^{{\rm el},(k)}
      &=Z_A\mathbf D_A\sum_\sigma\Delta\mathbf c_\sigma^{(k)},\\
    \mathcal L_F
      &=\mathbb E_{k\in\mathcal T_F}
        \left[\frac{1}{3N}\sum_A
                       \|\Delta\mathbf F_A^{{\rm el},(k)}\|_2^2\right].
  \end{aligned}
  \label{eq:training-force}
\end{equation}
For the initial training of NeuralPFT on the carbon chains, the loss is
$\mathcal L(\theta)+\lambda_F\mathcal L_F$. The eigenvalue
sum and density terms in Eq.~\eqref{eq:loss} use all SCF
steps. The force loss averages over the $3N$ Cartesian
force components of the $N$ atoms and only the last three
steps of each trajectory ($\mathcal T_F$). Nuclear repulsion
cancels at fixed geometry. Since the force error is linear
in the density error, this term requires no nuclear
derivatives of the network.

\paragraph{Optimization.}
We trained the models in Table~\ref{tab:training} from scratch with
AdamW~\cite{adam,adamw}, weight decay $10^{-4}$ and gradient
norm clipping at 5. Steps were shuffled each epoch. A linear
warm-up to $10^{-3}$ was followed by cosine decay~\cite{cosine}
to $5\times10^{-5}$. Table~\ref{tab:training} gives the loss
weights and training schedules.

\subsection{Hessian-free response fine-tuning}
\label{sec:response-training}

We fine-tune the 5~\AA{} NeuralPFT model in figure 5 on the same
2,000 zero-field trajectories used to train it, we refer to this model as NeuralPFT-R in that figure. 
To sample
several changes in potential close to self-consistency, we
take the last eight steps of each trajectory and number
them from 1 to 8. The two spin channels are identical for
the carbon chains, so we give the expressions for one spin.

\paragraph{Response loss.}
For each pair of adjacent SCF steps we compare the change in
the predicted coefficients $\mathbf c^{\rm out}=
\nabla_{\mathbf m}\mathcal E_{\theta,\sigma}$
with the change in the fitted coefficients $\mathbf c^{\rm ref}$
(Eqs.~\eqref{eq:scf-moments} and~\eqref{eq:training-pair}).
With $\|\mathbf x\|_{\mathbf S}^2=\mathbf x^\mathsf T
\mathbf S\mathbf x$, the additional loss per trajectory is
\begin{equation}
  \mathcal L_{\rm resp}=\frac{1}{7}\sum_{k=1}^{7}
  \frac{\|\delta_k\mathbf c^{\rm out}
          -\delta_k\mathbf c^{\rm ref}\|_{\mathbf S}^2}
       {\|\delta_k\widetilde{\mathbf m}\|_2^2+10^{-8}} .
  \label{eq:response-loss}
\end{equation}
The numerator is the integrated squared error in the
density change. We divide by the squared length of the
change in centred potential moments (Eq.~\eqref{eq:moment-gauge})
to compare the density response per unit change in
potential. The constant $10^{-8}$ in atomic units
regularizes the ratio near convergence.

\paragraph{Fine-tuning.}
Starting from epoch 198 of the carbon-chain model
(Table~\ref{tab:training}), we minimize
$\mathcal L(\theta)+\lambda_F\mathcal L_F+
\lambda_{\rm resp}\mathcal L_{\rm resp}$, averaging over
trajectories. We use all eight steps for the eigenvalue sum
and density and the last three for electronic forces, with
$(\lambda_{\mathcal E},\lambda_\rho,\lambda_F,\lambda_{\rm resp})
=(1,3000,50000,5000)$ in atomic units.
We fine-tune all parameters for 20 epochs with AdamW,
retaining the weight decay and gradient clipping of
Sec.~\ref{sec:sobolev}. We shuffle the geometries of each
chain independently each epoch (seed 42) and pair one
geometry from each chain per update.
The learning rate rises to $1.5\times10^{-5}$ over 15 updates
and decays to $1.5\times10^{-6}$ on a cosine schedule.

Every two epochs we evaluated the loss on the last four
steps of the 50 zero-field validation trajectories, retaining
the three-step force loss. The minimum occurred at epoch 20. We compared fine-tuning
settings using zero-field validation forces and existing
finite-field results for the two optimized chains in
Fig.~\ref{fig:carbon-chains}.
No finite-field data enters the loss.

\subsection{KSFormer architecture}
\label{sec:ksformer-implementation}

For a given spin $\sigma$, let $\mathbf X_\sigma^b$ denote
the spherical tensor features of all atoms entering block
$b$. The six blocks in Fig.~\ref{fig:neuralpft-overview}\textbf{a}
have the residual form
\begin{equation}
 \begin{aligned}
  \mathbf Y_\sigma^b
    &=\mathbf X_\sigma^b+
       \mathcal A_b\!\left(\mathrm{LN}_b(\mathbf X_\sigma^b)
                              +\mathbf u_\sigma\right),\\
  \mathbf X_\sigma^{b+1}
    &=\mathbf Y_\sigma^b+
       \mathcal F_b\!\left(\mathrm{LN}'_b(\mathbf Y_\sigma^b)\right).
 \end{aligned}
 \label{eq:ksformer-block}
\end{equation}
The attention layer $\mathcal A_b$ couples atoms to give
$\mathbf Y_\sigma^b$. The feedforward layer $\mathcal F_b$
then acts on each atom separately. The residual connections, merged layer
normalizations $\mathrm{LN}_b$ and $\mathrm{LN}'_b$, and
$64\to256\to64$ spherical SwiGLU feedforward layers follow
EquiformerV3~\cite{equiformerv3}. In KSFormer the occupation embedding
$\mathbf u_\sigma$ enters the scalar channels of each local
attention layer.

\paragraph{Input features.}
For each exponent $\alpha$ and angular momentum $\ell$, the
$2\ell+1$ centred moments on an atom transform as a spherical
tensor. A linear map shared over $m$ mixes the 12 zero-padded
radial channels into 64 features for each $\ell\leq4$, in
the real harmonic convention of e3nn~\cite{e3nn}.
The scalar features also receive an embedding of $Z_A$.

At a given potential the density depends on how many levels
are occupied. For each spin, $\mathbf u_\sigma$ embeds
$\Delta N_\sigma=2N_\sigma-N_0\in\{-2,-1,0,1,2\}$, analogously
to the charge and spin embeddings in OMol25~\cite{omol25}.
Only $\Delta N_\sigma$ is embedded. The absolute population
$N_\sigma$ enters the analytic terms in
Eq.~\eqref{eq:centered-spin-energy}. We add $\mathbf u_\sigma$
at initialization and after normalization in each attention block.
Both spins share all parameters.

\paragraph{Equivariant attention.}
The two $\mathrm{SO}(2)$ convolutions
of eSCN~\cite{escn} act in a frame aligned with the
interatomic axis, retaining $|m|\leq2$. The attention block
is adapted from the EquiformerV2~\cite{equiformerv2}
implementation in NeuralSCF~\cite{neuralscf}.
The order selection is combined with the rotation as in
EquiformerV3~\cite{equiformerv3}. KSFormer retains sigmoid
gating between the convolutions and uses spherical SwiGLU
only in the atomwise feedforward layer.

For atoms $A$ and $B$ at distance $r_{AB}<r_c$, we encode
the distance with $n_r$ Gaussians centred uniformly from
zero to $r_c$,
\begin{equation}
  b_p(r)=\exp\!\left[-\left((n_r-1)r/r_c-p\right)^2\right],
  \quad 0\leq p<n_r .
  \label{eq:attention-radial}
\end{equation}
We use $(r_c,n_r)=(7~\text{\AA},22)$ for QM9 and the mixed set
and $(5~\text{\AA},16)$ for the carbon chains, keeping the
spacing at $1/3$~\AA{}. These features modulate the input
channels through a multilayer perceptron and add a linear bias
to the attention scores. Each of four heads scores the
SiLU-activated scalars of the first convolution by a linear
map and receives 16 value channels from the second.

To make the contribution of a neighbour vanish smoothly at
$r_c$, we multiply its unnormalized attention weight by
$w(t)=(1-t)^3(1+3t+6t^2)$, with $t=r_{AB}/r_c$.
For neighbours $\mathcal N_A=\{B\ne A:r_{AB}<r_c\}$,
scores $z_{AB}$ and values $\mathbf V_{AB}$ rotated back to
the molecular frame, each head returns
\begin{equation}
  \mathbf y_A =
  \frac{\sum_{B\in\mathcal N_A} w(r_{AB}/r_c)\exp(z_{AB})\,\mathbf V_{AB}}
       {1+\sum_{B\in\mathcal N_A} w(r_{AB}/r_c)\exp(z_{AB})}.
  \label{eq:local-attention}
\end{equation}
The unit term represents a zero message, so the output
vanishes smoothly as the last neighbour reaches $r_c$.
A spherical linear map combines the four heads.

\paragraph{Readout.}
For final features $x_{A\sigma,\ell m c}$ in channel $c$,
the mean square over $m$ is rotationally invariant,
\begin{equation}
 h_{A\sigma,\ell c}=\frac{1}{2\ell+1}
   \sum_{m=-\ell}^{\ell} x_{A\sigma,\ell m c}^2,
   \qquad \ell=1,\ldots,4 .
 \label{eq:readout}
\end{equation}
Concatenating these invariants with the scalar features
gives a 320-component vector $\mathbf h_{A\sigma}$. A shared
$320\to64\to1$ network with SiLU activation maps this vector
to $e_{A\sigma}^\theta$ in Eq.~\eqref{eq:centered-spin-energy}.
Zero initialization of the final affine map gives the scaled
SAD as the initial density prediction.

\paragraph{Computational cost.}
At fixed nuclear positions we reuse the neighbour list, radial
features and rotations across blocks and SCF steps. For inference
we sort atoms into cubic cells of side $r_c$ and search each
atom's cell and its 26 neighbours. At bounded local atomic
density this gives $O(N)$ candidate pairs. Sorting and cell
lookup cost $O(N\log N)$ once per geometry. At fixed depth and
width, both the forward pass and differentiation for the
density cost $O(N)$ per step.

\subsection{Subquadratic scaling self-consistent inference}
\label{sec:scf-inference}

\paragraph{Initial density.}
We initialize the NeuralPFT SCF cycles with a superposition of atomic
densities (SAD)~\cite{vanlenthe2006}. For each distinct element,
we construct the neutral-atom density matrix from minimal atomic
orbitals (MINAO)~\cite{knizia2013} once and reuse the resulting
atomic orbital products at every centre of that element. At fixed
basis size per atom, assembling the SAD for $N$ atoms requires
$O(N)$ time and storage.

As in the reference calculations~\cite{pyscf,gpu4pyscf}, the
initial spin densities are
\begin{equation}
  \begin{aligned}
    \rho_\sigma^{(0)}(\vr)
      &=w_\sigma\sum_{A=1}^{N}\rho_{Z_A}^{\rm MINAO}(\vr-\vR_A),\\
    w_\sigma&=
      \begin{cases}
        1/2 & \text{restricted},\\
        N_\sigma/N_0 & \text{unrestricted}.
      \end{cases}
  \end{aligned}
  \label{eq:sad-initialization}
\end{equation}
Here $N_0$ is the neutral electron count, including only valence
electrons for pseudopotentials. Restricted ions thus start from
the neutral density, but KSFormer receives the prescribed spin
populations $N_\sigma$ from the first step. For broken-symmetry
calculations we perturb this guess as in Eq.~\eqref{eq:spin-start}.
In external field sweeps we use MINAO only at zero field and then reuse
the preceding converged density (Sec.~\ref{sec:evaluation}).

The initial spin densities determine the first KS spin potentials
(Fig.~\ref{fig:neuralpft-overview}\textbf{b}). At each step,
KSFormer gives the occupied eigenvalue sum and its derivatives
give the output spin densities. We use Pulay mixing (DIIS) to
update the input until both the density and total-energy converge.

\paragraph{Kohn--Sham potential.}
Let $\mathbf c_\sigma^{\rm in}$ denote the coefficients
of the input spin density and
$\mathbf c=\sum_\sigma\mathbf c_\sigma^{\rm in}$ those of
the total density. Projecting Eq.~\eqref{eq:ks-potential}
onto the Gaussians of Sec.~\ref{sec:reference-scf} gives
\begin{equation}
 \begin{aligned}
   \mathbf m_\sigma
     &=\mathbf m^{\rm ext}+\mathbf J\mathbf c
                                +\mathbf m_\sigma^{\rm xc},\\
   J_{ij}
     &=\iint\frac{g_i(\vr)g_j(\vr')}{|\vr-\vr'|}
                                      \,\dd\vr\,\dd\vr'.
 \end{aligned}
 \label{eq:iterated-moments}
\end{equation}
Here $\mathbf m^{\rm ext}$, $\mathbf J\mathbf c$ and
$\mathbf m_\sigma^{\rm xc}$ are the external, Hartree and
XC potential moments, respectively. At fixed geometry and
applied field only the last two terms change during SCF.

Each $J_{ij}$ is available analytically, but at fixed basis
size per atom the number of integrals grows as $O(N^2)$
for $N$ atoms. The same scaling applies to the attraction
of every nucleus to every Gaussian. The Ewald decomposition~\cite{sharmabeylkin}
in Eq.~\eqref{eq:scf-ewald} restricts explicit pair integrals
to short range and treats the long-range potential on a
uniform mesh.

\paragraph{External potential.}
For Goedecker--Teter--Hutter (GTH)
pseudopotentials~\cite{gth,hgh,krack} the local potential
outside each core approaches $-Z_A^{\rm val}/r_A$, where
$Z_A^{\rm val}$ is the valence charge of ion $A$.
Particle--mesh Ewald summation~\cite{pme} gives the smooth
part of this potential,
\begin{equation}
 v_{\rm long}(\vr)=-\sum_A Z_A^{\rm val}
 \frac{\operatorname{erf}(r_A/(\sqrt{2}\,s_{\rm ion}))}{r_A},
 \label{eq:ionic-long}
\end{equation}
with smoothing length $s_{\rm ion}=2$~bohr. The mesh
spacing is 0.38~bohr with 12-point Lagrange
interpolation per axis. Within 16~bohr of each ion a local
correction on the atomic grid restores the full GTH potential.
The nonlocal projectors $\hat V_{\rm NL}$ enter the reference
eigenvalue sum through $\hat T+\hat V_{\rm NL}$ in place
of $\hat T$ in Eq.~\eqref{eq:band}. They are fixed at a
given geometry, so the derivative with respect to the local
potential still gives the valence density.

For bare nuclei the same Coulomb operator used for the
Hartree potential acts on the source $-\sum_A Z_A s_A$,
where $s_A$ is a Gaussian of unit integral and exponent
$10^{12}$~bohr$^{-2}$ centred on nucleus $A$. The narrow
Gaussians are resolved analytically at short range. Three
$p$ functions proportional to their Cartesian derivatives
give the electronic field at each nucleus after convergence
(Sec.~\ref{sec:forces}). Nuclear self-interactions are
excluded from $E_{\rm nn}$ in both cases.

A uniform electric field $\mathbf E$ adds
$\mathbf E\cdot\int\vr\,g_i(\vr)\,\dd\vr$ to the external
moment $m_i^{\rm ext}$ and $-\sum_A Z_A\mathbf E\cdot\vR_A$
to the nuclear energy in the all-electron calculations.

\paragraph{Hartree potential.}
The Hartree moments $\mathbf m^{\rm H}=\mathbf J\mathbf c$
also give the Hartree energy
$E_{\rm H}=\tfrac12\mathbf c^\mathsf T\mathbf m^{\rm H}$.
For the short-range part of Eq.~\eqref{eq:scf-ewald}, we
evaluate $\mathbf J_{\rm short}$ analytically with
\textsc{libcint}~\cite{libcint} using a cell list with a
22~bohr cutoff.

The mesh only needs to resolve a smoothed density, even
when the electron density has sharp peaks near nuclei.
To see why, consider the Fourier transform of the long-range
Ewald kernel $K_{\rm long}(r)=\operatorname{erf}(\omega r)/r$
at wave number $k=|\mathbf k|>0$~\cite{sharmabeylkin},
\begin{equation}
  \widehat K_{\rm long}(k)
    =e^{-k^2/(8\omega^2)}\,\frac{4\pi}{k^2}\,e^{-k^2/(8\omega^2)} .
  \label{eq:ewald-factors}
\end{equation}
Each exponential suppresses high spatial frequencies.
We apply one to $g_i$ and the other to $g_j$ in Fourier
space. Their long-range interaction then equals the ordinary
Coulomb interaction between the smoothed functions $\bar g_i$
and $\bar g_j$. We obtain these directly in real space by
replacing the exponential in Eq.~\eqref{eq:potential-moments},
\begin{equation}
  e^{-\alpha r_A^2}\ \longrightarrow\
  \left(\frac{\beta}{\alpha}\right)^{\ell+3/2}e^{-\beta r_A^2},
  \qquad \frac{1}{\beta}=\frac{1}{\alpha}+\frac{1}{2\omega^2}.
  \label{eq:hartree-smoothing}
\end{equation}
Since $\beta<2\omega^2$ even for tight core functions, we use
the same mesh spacing $h=0.90$~bohr for valence and all-electron densities,
with $\omega=0.42$ and $0.36$~bohr$^{-1}$, respectively.

At each SCF step we sample the smoothed density
$\boldsymbol{\rho}_g$ at mesh points $\mathbf x_p$, compute its
Coulomb potential $\mathbf u_g$ by fast Fourier transforms
(FFTs) and project the potential back onto the same smoothed
Gaussians~\cite{gpw},
\begin{equation}
 \begin{aligned}
  \boldsymbol{\rho}_g &= \mathbf B\mathbf c,
        \qquad B_{pi}=\bar g_i(\mathbf x_p),\\
  \mathbf u_g &=\mathcal F^{-1}\!\left[
       \widehat G_{\rm free}\odot\mathcal F(\boldsymbol{\rho}_g)\right],\\
  \mathbf m^{\rm H} &\simeq \mathbf J_{\rm short}\mathbf c+
                       h^3\mathbf B^\mathsf T\mathbf u_g .
 \end{aligned}
 \label{eq:hartree-mesh}
\end{equation}
Here $\odot$ denotes pointwise multiplication. To avoid
periodic images we zero-pad each axis of $L$ points to at
least $2L-1$ before the forward FFT and retain only the
original mesh after the inverse FFT.

Since $\mathbf B$ already accounts for the Ewald smoothing,
the mesh kernel represents $1/r$ in free space. Following
Martyna and Tuckerman~\cite{martyna,hine}, we evaluate it
with a separate smoothing length $s=3h$,
\begin{equation}
 \widehat G_{\rm free}=
 h^3\mathcal F\!\left[\frac{\operatorname{erf}(r/(\sqrt{2}s))}{r}\right]
 +\frac{4\pi}{k^2}\left(1-e^{-s^2k^2/2}\right).
 \label{eq:green-free}
\end{equation}
The first term uses the unnormalized FFT of the smooth
kernel at mesh displacements. The second is the analytic
transform of the remainder, including its $k=0$ limit
$2\pi s^2$. We reuse $\widehat G_{\rm free}$, $\mathbf B$
and $\mathbf J_{\rm short}$ throughout SCF.

\paragraph{XC potential.}
Spin-PBE~\cite{pbe} depends on the densities and their first
derivatives. On an atomic grid of points $\vr_a$ and weights
$w_a$, the XC energy is $E_{\rm xc}=\sum_a w_a f_{\rm xc}(\vr_a)$,
where $f_{\rm xc}$ is the energy per unit volume. Since
$\partial \rho_\sigma/\partial c_{i\sigma}=g_i$, differentiating
this expression with respect to $c_{i\sigma}$ gives the
potential moments directly in the weak form~\cite{pople},
\begin{equation}
  m^{\rm xc}_{i\sigma}=\sum_a w_a\left[
     \frac{\partial f_{\rm xc}}{\partial \rho_\sigma}g_i
     +\frac{\partial f_{\rm xc}}{\partial(\nabla \rho_\sigma)}
       \cdot\nabla g_i\right]_{\vr_a}.
  \label{eq:scf-weak}
\end{equation}
This avoids a numerical divergence of the gradient term.
The PBE derivatives are evaluated with GPU
Libxc~\cite{gpu4pyscf,libxc} on level-3 atomic grids.
Where $\rho_\sigma\leq0$, the density, its gradient and the
corresponding XC derivative are set to zero for that spin.

\paragraph{Becke partitioning.}
For a semilocal functional the number of grid points grows
linearly with $N$, but the full Becke partition couples
each point to all atoms~\cite{becke,treutler,stratmann}.
Tapering each atom's contribution smoothly from one to zero
between 13 and 17~bohr before normalization makes the
partition local.
Screening Gaussians with $\alpha r_A^2>60$ likewise limits
the number of active functions per point at bounded local
density. The grid and weights are fixed throughout SCF.

\paragraph{SCF loop.}
For a MINAO start, only the initial guess is in the orbital basis. The atomic
orbital products enter XC directly. For the Hartree term,
a charge-conserving fit to the auxiliary $s$ functions
leaves a short-ranged difference
$\delta v_0=v_{\rm H}[\rho_0]-v_{\rm H}[\tilde{\rho}_0]$ between
the potentials of the MINAO density $\rho_0$ and its fit
$\tilde{\rho}_0$. This gives the one-time corrections
$\inner{g_i}{\delta v_0}$ to the Hartree moments and
$\tfrac12\inner{\rho_0+\tilde{\rho}_0}{\delta v_0}$ to the energy.

At step $k$, KSFormer supplies the eigenvalue sum and the
output coefficients
$\mathbf c_\sigma^{\rm out}=\nabla_{\mathbf m_\sigma}
\mathcal E_{\theta,\sigma}$. The total energy $E^{(k)}$
follows from Eq.~\eqref{eq:stationary} evaluated with the
\emph{input} densities that generated the potential. The
difference between output and input densities measures
the deviation from stationarity with respect to the
potential~\cite{harris,foulkes}. From the second step onwards
both densities are in the auxiliary basis, giving
\begin{equation}
  \frac{\delta E_\theta}{\delta v_{s,\sigma}}
  =\widehat{\rho}_\sigma-\rho_\sigma^{\rm in}
  =\sum_i\delta_{i\sigma}g_i,
  \label{eq:scf-residual}
\end{equation}
where $\widehat{\rho}_\sigma$ is the output density and
$\boldsymbol\delta_\sigma=\mathbf c_\sigma^{\rm out}
-\mathbf c_\sigma^{\rm in}$. For a MINAO start, the first output serves as
the second input. Subsequent steps use Pulay
DIIS~\cite{diis,pulaydiis} in the Gaussian basis. With field
continuation both densities are in this basis from the first
step, so we use DIIS immediately. 
Within our DIIS implementaion,
for up
to six recent inputs $\mathbf c_\sigma^j$ and residuals
$\boldsymbol\delta_\sigma^j$, a common set of weights $w_j$
for both spins minimizes the sum of squared overlaps of
the combined residual with the Gaussians,
\begin{equation}
  \begin{aligned}
    \mathbf w&=\underset{\sum_j w_j=1}{\operatorname{arg\,min}}
       \sum_\sigma\left\|\sum_j w_j
                         \mathbf S\boldsymbol\delta_\sigma^j\right\|_2^2,\\
    \mathbf c_\sigma^{k+1}
      &=\sum_j w_j(\mathbf c_\sigma^j+
                              \eta\boldsymbol\delta_\sigma^j).
  \end{aligned}
  \label{eq:mix}
\end{equation}
The mixing fraction is $\eta=0.5$ by default. The constraint
$\sum_j w_j=1$ preserves the population of each spin.
Convergence requires both a small relative density residual
and a small change in the total energy,
\begin{equation}
  \begin{aligned}
    \max_{\sigma:N_\sigma>0}
      \frac{\|\boldsymbol\delta_\sigma\|_S}
           {\|\mathbf c_\sigma^{\rm in}\|_S}
      &\leq10^{-4},\qquad
      \|\mathbf x\|_S^2=\mathbf x^\mathsf T\mathbf S\mathbf x,\\
    |E^{(k)}-E^{(k-1)}|&\leq10^{-5}~{\rm Ha}.
  \end{aligned}
  \label{eq:scf-tolerances}
\end{equation}
The default limit is 60 iterations per attempt. The Hartree
mesh extends 15~bohr beyond the nuclei on each side for GTH
and 16~bohr for all-electron calculations. Unconverged GTH
calculations restart from MINAO with 16~bohr padding.
Section~\ref{sec:evaluation} gives the additional attempts
for the mixed set and tighter tolerances for field response.

\paragraph{Computational cost.}
At fixed basis size per atom, grid resolution and bounded
local atomic density, the short-range integrals, atomic
quadrature, Gaussian projections and fixed-history DIIS
each cost $O(N)$ per step. The FFTs on the padded mesh of
$N_g$ points cost $O(N_g\log N_g)$. Adding the cost of
KSFormer (Sec.~\ref{sec:ksformer-implementation}) gives,
for $I$ SCF iterations including restarts,
\begin{equation}
  T_{\rm SCF}
    =O\!\left(N\log N+I(N+N_g\log N_g)\right).
  \label{eq:scf-cost}
\end{equation}
The first term includes the neighbour search. For bounded
$I$ and $N_g=O(N)$, the overall cost is $O(N\log N)$.
Empty space in the molecular bounding box can increase $N_g$.
Electrostatics, quadrature and mixing use double precision.

\subsection{Forces and electric-field response}
\label{sec:forces}

\paragraph{Hellmann--Feynman forces.}
For an all-electron calculation in a uniform field $\mathbf E$,
the Hellmann--Feynman force on nucleus $A$ follows directly
from the converged total density $\rho^\star$~\cite{feynman,sigmatzhf},
\begin{equation}
  \begin{aligned}
    \mathbf F_A^{\rm HF}[\rho^\star,\mathbf E]
       &=Z_A\bigl(\mathbf D_A[\rho^\star]+\mathbf E\bigr)\\
       &\quad+\sum_{B\ne A}Z_AZ_B
           \frac{\vR_A-\vR_B}{|\vR_A-\vR_B|^3}.
  \end{aligned}
  \label{eq:scf-hf}
\end{equation}
The electronic field $\mathbf D_A[\rho^\star]$ of
Eq.~\eqref{eq:fit-field} is evaluated from the orbital
density for PBE and the final unmixed Gaussian density for
NeuralPFT. The PBE reference excludes finite-basis Pulay
terms~\cite{pulayforce}.

\paragraph{Energy gradients.}
For NeuralPFT the electrostatic force can differ from the
negative gradient of the total energy. To see this, consider
a displacement of nucleus $A$ at fixed $\mathbf E$. Along a
smooth branch of SCF solutions the implicit derivatives of
the densities and potentials multiply the vanishing first
variations in Eq.~\eqref{eq:fixedpoint}~\cite{helgakergrad}.
With $\nabla_A=\partial/\partial\vR_A$, this leaves
\begin{equation}
  \begin{aligned}
    \mathbf F_{A,\theta}^{\rm grad}
      &=-\nabla_A E_\theta^\star
       =-\left.\nabla_A E_\theta\right|_{\{\rho_\sigma^\star\},v_s^\star}\\
      &=\mathbf F_A^{\rm HF}[\rho^\star,\mathbf E]
       -\left.\nabla_A\mathcal E_\theta[v_s;\vR]\right|_{v_s^\star}.
  \end{aligned}
  \label{eq:force}
\end{equation}
At fixed real-space potential $v_s^\star$ the exact
all-electron Hamiltonian is independent of the nuclear
positions. In NeuralPFT the last term survives because
the Gaussian centres move with the nuclei~\cite{pulayforce}
and KSFormer depends explicitly on the geometry.

\paragraph{Field-induced forces.}
Taking the difference between energy gradients at the
same geometry cancels field-independent errors. We add
this difference in forces to the zero-field electrostatic
force,
\begin{equation}
  \begin{aligned}
    \Delta E_\theta^\star(\vR,\mathbf E)
      &=E_\theta^\star(\vR,\mathbf E)-E_\theta^\star(\vR,\mathbf 0),\\
    \mathbf F_A^{\rm NPFT}(\vR,\mathbf E)
      &=\mathbf F_A^{\rm HF}[\widehat{\rho}_0,\mathbf 0]
        -\nabla_A\Delta E_\theta^\star(\vR,\mathbf E).
  \end{aligned}
  \label{eq:field-force}
\end{equation}
Here $\widehat{\rho}_0$ is the converged zero-field density.
The two energies follow from separate SCF calculations.
Nuclear repulsion cancels, while the nuclear coupling to
the field contributes $Z_A\mathbf E$. Since the zero-field
force can differ from $-\nabla_A E_\theta^\star(\vR,\mathbf 0)$,
the combined force need not be conservative.

\paragraph{Gradient evaluation.}
At self-consistency $\partial\mathcal E_\theta/\partial
m_{i\sigma}=c_{i\sigma}$. Derivatives of the moments therefore
cancel between the eigenvalue sum and the potential--density
pairing in Eq.~\eqref{eq:stationary}. In the moving basis
Eq.~\eqref{eq:force} becomes
\begin{equation}
  \begin{aligned}
    \nabla_A E_\theta^\star
      &=\left.\nabla_A\mathcal E_\theta\right|_{\{\mathbf m_\sigma\}}
        +\sum_i c_i\nabla_A m_i^{\rm ext}\\
      &\quad+\left.\nabla_A(E_{\rm H}+E_{\rm xc})\right|_{\{\mathbf c_\sigma\}}
        +\nabla_A E_{\rm nn},
  \end{aligned}
  \label{eq:moment-energy-gradient}
\end{equation}
where $c_i=\sum_\sigma c_{i\sigma}$ and
$m_i^{\rm ext}=\inner{g_i}{v_{\rm ext}}$. PyTorch gives the
first term at fixed moments. The two-centre Coulomb integrals
and field coupling have analytic derivatives. For PBE XC,
central differences at $\pm2\times10^{-4}$~bohr along each
Cartesian coordinate include the motion of the Gaussians and
atomic grids and the change in quadrature weights at fixed
coefficients. These double-precision derivatives require no
additional SCF calculations. The dense Coulomb derivatives
and $6N$ displaced XC quadratures per field are excluded
from Eq.~\eqref{eq:scf-cost}.

\paragraph{Dipole and polarizability.}
Let $\mathbf E=F\mathbf e$, with signed strength $F$ along
the unit vector $\mathbf e$. For PBE and NeuralPFT the
converged density $\rho_F^\star$ gives the longitudinal dipole
and the curvature of the total energy $U(F)$, including
nuclear field coupling, gives the polarizability,
\begin{equation}
  \begin{aligned}
    \mu_\parallel(F)&=\mathbf e\cdot\left[
      \sum_A Z_A\vR_A-\int\vr\, \rho_F^\star(\vr)\,\dd\vr\right],\\
    \alpha_\parallel(F)&\simeq
      \frac{2U(F)-U(F+h_F)-U(F-h_F)}{h_F^2}.
  \end{aligned}
  \label{eq:field-observables}
\end{equation}
Here $h_F$ is the field increment. For ions a change of
origin shifts the dipole by a constant and the energy by a
term linear in $F$. The Cartesian origin is therefore fixed
throughout each field sweep.

\subsection{Datasets and reference calculations}
\label{sec:datasets}

\paragraph{Level of theory.}
The PBE trajectories~\cite{pbe} were generated with
PySCF 2.15.1 and, for GTH, GPU4PySCF 1.9.3~\cite{pyscf,gpu4pyscf},
using level-3 grids, MINAO initialization~\cite{knizia2013}, an
energy tolerance of $10^{-10}$~Ha and Coulomb-metric density
fitting (RI-J)~\cite{mintmire,rij}. For QM9 and the mixed
set (Figs.~\ref{fig:qm9-learning-curves} and~\ref{fig:mixed-pbe})
the calculations used GTH-PBE pseudopotentials, GTH-TZVP
orbitals~\cite{gth,hgh,krack,quickstep} and an even-tempered
Coulomb fitting basis of exponent ratio 2. The all-electron
chain calculations (Figs.~\ref{fig:carbon-chains}
and~\ref{fig:field-response}) used $\sigma$TZHF
orbitals~\cite{sigmatzhf,bse} and def2-universal-JKFIT~\cite{jkfit}
for Coulomb fitting. The Gaussian basis for NeuralPFT
(Sec.~\ref{sec:reference-scf}) was common to both.

\paragraph{QM9.}
Nested training sets of 500, 1,000, 2,000 and 4,000
closed-shell QM9 molecules~\cite{qm9} supplied 6,945, 13,872,
27,697 and 55,429 steps, respectively. Each set was used
with and without density supervision. To isolate the effect
of later SCF iterations, one additional model was trained
on just the first five steps of all 4,000 trajectories
(20,000 steps). Validation and testing used complete
trajectories for 100 and 500 molecules, respectively. The
SCF comparison used the same 50 test molecules for all
models (Fig.~\ref{fig:qm9-learning-curves}\textbf{b}).

\paragraph{Charge and spin states.}
In Fig.~\ref{fig:mixed-pbe} a family comprises all electronic
states at one geometry. Each QM9 parent belongs to a single
partition across datasets. Training comprised 1,024 QM9
singlets, 684 QMspin carbene pairs~\cite{qmspin} and 568
QM9star radical families~\cite{qm9star} (4,096 states,
85,480 steps). Each carbene pair comprises a restricted
singlet and an unrestricted triplet at the same geometry,
optimized for either the singlet or the triplet. Each radical family contains a neutral doublet
and closed-shell cation and anion at the doublet geometry.
All 2,844 training states with spin projection
$M_S=(N_\uparrow-N_\downarrow)/2=0$ were restricted.
Validation and testing each used 100 distinct families per
dataset (600 states). The test families were sampled without
replacement (seed 42) and shared across models.

\paragraph{Orbital occupations.}
Filling the lowest eigenstates of the final KS Hamiltonian
can change the occupations of an SCF solution. To quantify
this effect, let $\Delta\mathbf P_\sigma$ be the difference
between the resulting and terminal spin density matrices
and $\mathbf S_{\rm AO}$ the orbital overlap matrix. The
residual norm in an orthonormal basis is
\begin{equation}
 R_{\rm AO}^2=\sum_\sigma\operatorname{Tr}
     [(\Delta\mathbf P_\sigma\mathbf S_{\rm AO})^2].
 \label{eq:reference-residual}
\end{equation}
After up to 100 DIIS iterations and, if needed, 50
augmented-Hessian macroiterations~\cite{ciah}, $R_{\rm AO}$
exceeded $10^{-4}$ for 241 training, 34 validation and 36 test
states in the mixed set, all restricted. For 33 of these test
states $R_{\rm AO}\simeq2$, consistent with a change of one
doubly occupied orbital. We retained these states, using
terminal energies and densities for evaluation and the paired
targets of Sec.~\ref{sec:reference-scf} for training.

\paragraph{Spin-symmetry breaking.}
At the triplet-optimized geometries of QMspin 113121 and
065542, the unrestricted $M_S=0$ calculations started from
matching perturbed MINAO guesses for PBE and NeuralPFT.
The perturbations $\delta\mathbf P_\alpha$ and
$\delta\mathbf P_\beta$ to the two spin density matrices
mix the carbene carbon's $2s$ and out-of-plane $2p$ orbitals,
$|s\rangle$ and $|p\rangle$, with opposite signs. This
breaks spin symmetry~\cite{perdewsymmetry} while preserving
the total density and both spin populations,
\begin{equation}
 \delta\mathbf P_\alpha=-\delta\mathbf P_\beta
    =0.05\big(|s\rangle\langle p|+|p\rangle\langle s|\big).
 \label{eq:spin-start}
\end{equation}
The two spins then relaxed independently. The comparisons
include restricted and $M_S=1$ solutions. A 0.10~Ha level
shift stabilized the restricted PBE solution of 113121.
Neither example entered training or validation.

\paragraph{Carbon chains.}
For $\mathrm{C}_{10}\mathrm H_2$ and $\mathrm{C}_{10}\mathrm H_3^+$,
we inferred the order of 5,000 molecular dynamics frames per chain
from mass-weighted distances between published geometries~\cite{chargemlip,kodata}.
Discarding 100 frames at each end left 4,800 frames per chain
in five consecutive blocks of 960. Each supplied 200 training frames
and separate 100-frame validation and test windows with
120-frame gaps to limit temporal correlations. Of 4,096
candidate splits per chain, we selected the one minimizing
the largest difference in empirical cumulative distributions
between any partition and the full pool across eight
descriptors (end-to-end distance, global and local bending,
bond-length alternation, mean C--C and C--H distances and
both terminal C--C distances). Five frames per holdout window
gave 50 validation and 50 finite-field test geometries alongside
2,000 zero-field training geometries.

The chains in Fig.~\ref{fig:carbon-chains} were relaxed from the
published coordinates using analytic PBE gradients including
basis and grid derivatives, delocalized internal coordinates
and geomeTRIC's \texttt{GAU\_TIGHT} criteria~\cite{geometric,pulayforce}.
Finite-field single points used energy and orbital-gradient
tolerances of $10^{-11}$~Ha and $10^{-6}$, respectively.
The zero-field PBE solutions of the test frames were reused.

\paragraph{Model selection.}
Table~\ref{tab:training} summarizes training from scratch in atomic units
(seed 42). We shuffled the SCF steps within each trajectory,
then shuffled groups of up to eight steps for QM9 and the
mixed set and up to five for the chains. For QM9 and the
mixed set, a full update combined two batches of 64 steps.
The lowest validation loss determined the checkpoint for
these datasets. Energy-only models used $\lambda_{\rho}=0$.

For the chains, the lowest validation MAE in electronic
force components on the last three steps of each trajectory
determined the NeuralPFT checkpoint used in both
Figs.~\ref{fig:carbon-chains} and~\ref{fig:field-response}
and as the starting point for NeuralPFT-R
(Sec.~\ref{sec:response-training}).
KSFormer used single precision for training and GTH inference
and double precision for all-electron inference.

\begin{table}[t]
 \caption{NeuralPFT training from scratch and checkpoint selection for
 self-consistent inference. Each state contributes one
 trajectory. Batch sizes count SCF steps per optimizer update.}
 \label{tab:training}
 \begin{ruledtabular}
 \begin{tabular}{lrrrr}
  & \multicolumn{2}{c}{QM9} & Mixed & Chains\\
  \cline{2-3}
  SCF steps used & All & First five & All & All\\
  \hline
  Training states & 4,000 & 4,000 & 4,096 & 2,000\\
  Training steps & 55,429 & 20,000 & 85,480 & 35,454\\
  Validation states & 100 & 100 & 600 & 50\\
  Validation steps & 1,381 & 1,381 & 12,648 & 876\\
  $\lambda_{\mathcal E}$ & 1 & 1 & 1 & 1\\
  $\lambda_{\rho}$ & 16 & 16 & 16 & 300\\
  $\lambda_F$ & 0 & 0 & 0 & 1,000\\
  Batch size & 128 & 128 & 128 & 11\\
  Warm-up updates & 100 & 100 & 100 & 1,600\\
  Training epochs & 100 & 100 & 100 & 200\\
  Selected epoch & 97 & 94 & 99 & 198\\
 \end{tabular}
 \end{ruledtabular}
\end{table}

\subsection{Comparison models}
\label{sec:comparison-models}

\paragraph{M-OFDFT.}
For Fig.~\ref{fig:qm9-learning-curves} we retrained the
Graphormer3D model of Zhang \emph{et al.}~\cite{mofdft,graphormer}
on the same 4,000 QM9 molecules. All-electron
PBE/6-31G(2df,p)~\cite{g631} calculations with level-2 grids,
a 1~meV energy tolerance and Coulomb fitting (exponent ratio
1.7) supplied 30,231 steps. The M-OFDFT density coefficients
$\mathbf p_k$ at step $k$ follow from a joint fit to the
Coulomb and nuclear-attraction equations (exponent ratio 2.5).

M-OFDFT learns a correction to the APBE kinetic energy
$T_0$~\cite{apbe}. With $V=E_{\rm H}+E_{\rm xc}+
\inner{v_{\rm ext}}{\rho}$ and KS electronic energy
$E_{{\rm KS,el},k}$ excluding nuclear repulsion, the energy
and gradient targets are~\cite{mofdft}
\begin{equation}
  \begin{aligned}
    y_k &=E_{{\rm KS,el},k}-V(\mathbf p_k)-T_0(\mathbf p_k),\\
    \mathbf g_k&=-\sum_{j<k}w_{k-1,j}\nabla V(\mathbf p_j)
                       -\nabla T_0(\mathbf p_k),
  \end{aligned}
  \label{eq:mo-labels}
\end{equation}
where $w_{k-1,j}$ is the DIIS weight of step $j$ in update
$k-1$ and $\nabla$ acts on the density coefficients.
The loss combines absolute energy error, the norm of the
gradient error projected onto the constant-charge subspace
and the norm of the standardized error in
$\mathbf p_{\rm final}-\mathbf p_k$, the displacement to
the final reference density,
with weights $1$, $0.12$ and $0.005$ in the model's units.

The network used local frames, symmetric overlap coordinates,
477 coefficient channels, 12 layers of width 768, 32 heads,
128 Gaussian kernels and dropout 0.1. Training from scratch
(seed 1) used Adam~\cite{adam} with
$(\beta_1,\beta_2)=(0.95,0.99)$, batch size 128 and gradient
clipping at 5. The learning rate increased linearly to
$10^{-4}$ over 35 epochs and decreased linearly to epoch 700.

The initial coefficients are the fitted MINAO guess
$\mathbf p_0$ plus the learned ProjMINAO correction.
Minimization of the total energy $E_{\rm tot}$ proceeds
by 1,000 projected gradient steps,
\begin{equation}
  \mathbf p\leftarrow\mathbf p-10^{-3}
  \left(\mathbf I-\frac{\mathbf q\mathbf q^\mathsf T}
             {\mathbf q^\mathsf T\mathbf q}\right)
  \nabla_{\mathbf p}E_{\rm tot},
  \label{eq:mo-update}
\end{equation}
where $\mathbf I$ is the identity and $\mathbf q$ contains
the integrals of the M-OFDFT basis functions. The reported
energy and density correspond to the iterate $i$ with the
smallest absolute energy change $|E_i-E_{i-1}|$. A separate
evaluation at the fitted PBE density isolates the error
in the functional.

\paragraph{Direct energy models.}
The three models in Fig.~\ref{fig:mixed-pbe}\textbf{a}
minimize the MAE in $E_{\rm tot}^{\rm PBE}-\sum_A\epsilon_{Z_A}$,
with elemental energies $\epsilon_Z$ fitted by least squares
on the training set. All runs used seed 42, batches of 16
states, AdamW~\cite{adamw}, cosine decay~\cite{cosine} and
selection by validation energy MAE over 100 epochs.

\emph{KSFormer (Direct)} uses the same 7~\AA{} encoder architecture
as NeuralPFT in Fig.~\ref{fig:mixed-pbe}
(Sec.~\ref{sec:ksformer-implementation}). We train it separately
on total energies alone. Both models have 8,218,345 trainable parameters.
The centred KS potentials of the MINAO guess give the atomic
invariants $\mathbf h_{A\sigma}$. Averaging over spins before
the nonlinear readout $f_\theta$ makes the energy invariant
to exchange of the spin labels,
\begin{equation}
  E_{\rm dir}=\sum_A\left[\epsilon_{Z_A}
   + f_\theta\!\left(\frac{\mathbf h_{A\uparrow}
                       +\mathbf h_{A\downarrow}}{2}\right)\right].
  \label{eq:direct}
\end{equation}
\emph{DimeNet++-SC} augments the PyTorch Geometric
implementation of DimeNet++~\cite{dimenet,pyg} with
SpookyNet embeddings~\cite{spooky} of charge and multiplicity
minus one, added to the elemental features before edge
construction. The model used four interaction blocks,
128 channels, seven angular and six radial basis functions,
a 5~\AA{} cutoff and up to 32 neighbours. DimeNet++-SC and
KSFormer (Direct) shared a peak learning rate of
$5\times10^{-4}$ and weight decay $10^{-5}$, with selected
epochs 83 and 85, respectively.

\emph{eSEN}~\cite{esen} used trainable charge and multiplicity
embeddings, four layers, 128 channels, $\ell_{\max}=|m|_{\max}=2$,
64 radial Gaussians, a 6~\AA{} cutoff and up to 30 neighbours.
The peak learning rate was $4\times10^{-4}$ with weight decay
$10^{-3}$ and exponentially averaged weights (decay 0.999,
epoch 40).

\paragraph{MACE-POLAR-1.}
The medium model~\cite{mace,macepolar} was trained from
scratch on the same 2,000 zero-field geometries as NeuralPFT
(Fig.~\ref{fig:field-response}). Neither model received
dipole or polarizability labels. MACE-POLAR-1 used a 6~\AA{}
cutoff, two interaction layers, correlation order three,
512 scalar and 512 vector channels and two electrostatic
updates with atomic monopoles and dipoles. The loss was
\begin{equation}
  \mathcal L_{\rm MACE}=
    \left\langle\frac{|\delta U|}{N}\right\rangle_{\rm geom}
      +10\left\langle\|\delta\mathbf F_A\|_2\right\rangle_{\rm atom},
  \label{eq:mace-loss}
\end{equation}
with errors $\delta U$ and $\delta\mathbf F_A$ relative to
PBE energies (eV) and Hellmann--Feynman forces (eV\,\AA$^{-1}$),
averaged over geometries and atoms, respectively.
Training used Adam~\cite{adam} (seed 123, batch size 12)
with an initial learning rate of $10^{-5}$, reduced by a
factor of 0.8 after a validation plateau of 50 epochs.
The minimum validation loss occurred at epoch 384 of 400.
Forces and longitudinal dipoles follow from $-\nabla_A U$
and $-\partial U/\partial F$, respectively.

\subsection{Evaluation and statistical analysis}
\label{sec:evaluation}

\paragraph{Energies and densities.}
Figure~\ref{fig:qm9-learning-curves}\textbf{a} compares
eigenvalue sums and spin densities at fixed reference
potentials. Panel \textbf{b} compares total energies and
densities after SCF or density minimization. Each method
has a PBE reference with its own orbital basis and core
treatment. For a prediction $\widehat{\rho}$ and fitted PBE
density $\rho_{\rm ref}$ containing $N_{\rm ref}$ electrons,
the relative density error in percent on level-4 atomic
grids is
\begin{equation}
  \epsilon_{\rho}=\frac{100}{N_{\rm ref}}
     \int|\widehat{\rho}(\vr)-\rho_{\rm ref}(\vr)|\,\dd\vr.
  \label{eq:relative-error}
\end{equation}
For one spin channel
$N_{\rm ref}=N_\sigma$, with averages over 6,986 test steps
or 500 molecules at a given step. For converged total
densities $N_{\rm ref}=N_e$. The initial NeuralPFT density
in the mixed benchmark is the derivative of the trained
functional at the MINAO potential.

\paragraph{Vertical energy differences.}
Energy differences are formed at fixed geometry before
computing errors relative to PBE. The restricted singlet
and triplet energies of each carbene give the spin gap
$\Delta E_{\rm ST}$. For radicals the neutral, cation and
anion energies $E_0$, $E_+$ and $E_-$ give the ionization
potential $I_{\rm v}$, electron affinity $A_{\rm v}$ and
fundamental gap $E_{\rm gap}$,
\begin{equation}
  \begin{aligned}
    \Delta E_{\rm ST}&=E_{\rm RKS}-E_{\rm triplet},\\
    I_{\rm v}&=E_+-E_0,\quad A_{\rm v}=E_0-E_-,\\
    E_{\rm gap}&=I_{\rm v}-A_{\rm v}.
  \end{aligned}
  \label{eq:vertical}
\end{equation}
The trajectories in Fig.~\ref{fig:mixed-pbe}\textbf{b} are
relative to each method's converged restricted energy.
PBE energies follow orbital updates, whereas NeuralPFT
evaluates Eq.~\eqref{eq:stationary} at the input density.

\paragraph{Convergence and timing.}
Of 600 NeuralPFT calculations in Fig.~\ref{fig:mixed-pbe}\textbf{a},
593 converged on the first attempt. For the seven states
still unconverged after the second attempt, we allowed up
to 120 steps at each of 15, 16 and 17~bohr padding, stopping at
convergence. Only the middle restart used $\eta=0.25$ and
ten DIIS vectors and the cations
of QM9star 064202, 118590 and 123521 remained unconverged with this as well.
For all models we excluded these families from $I_{\rm v}$
and $E_{\rm gap}$ and retained them for $A_{\rm v}$.

For Fig.~\ref{fig:qm9-learning-curves}\textbf{b} we timed one molecule at a time on an NVIDIA GeForce RTX 5060 Ti. 
Wall times
include initialization, setup, and the full SCF cycle including the model predictions.
Model loading, input preparation and scoring are excluded.
These timings use the cell list of
Sec.~\ref{sec:ksformer-implementation}. Training and accuracy
evaluations used the same neighbour criterion, applied to all
intramolecular pairs. M-OFDFT timings cover all 1,000 evaluations.

\paragraph{Charge redistribution.}
For atom $A$ with spherical neutral-atom PBE/$\sigma$TZHF
density $\rho_A^0$, the Hirshfeld charge $Q_A$~\cite{hirshfeld}
and the molecular electrostatic potential $\Phi$ in
Fig.~\ref{fig:carbon-chains} are
\begin{equation}
  \begin{aligned}
    Q_A&=Z_A-\int \frac{\rho_A^0(\vr)}{\sum_B \rho_B^0(\vr)}
                         \rho(\vr)\,\dd\vr,\\
    \Phi(\vr)&=\sum_A\frac{Z_A}{|\vr-\vR_A|}-v_{\rm H}[\rho](\vr).
  \end{aligned}
  \label{eq:hirshfeld}
\end{equation}
The charges use level-3 molecular quadrature. The maps of
$\rho$ and $\Phi$ span $32\times8$~bohr on $1024\times256$
grids in the molecular plane and 3~bohr above it,
respectively. The PBE maps use the orbital density for $\rho$
and a charge-conserving Coulomb fit for $\Phi$. Both
NeuralPFT maps follow from the converged Gaussian coefficients.
The applied potential is excluded from $\Phi$.

\paragraph{Finite fields.}
For each fixed test geometry the field axis $\mathbf e$
runs from C1 to C10. Figure~\ref{fig:carbon-chains} compares
zero field with $F=+0.004$~a.u. ($+0.206$\,V/\AA{}).
The nine signed field strengths in Fig.~\ref{fig:field-response} are
\[
 F\in\{0,\pm0.0005,\pm0.001,\pm0.002,\pm0.004\}~{\rm a.u.}
\]
Six additional fields at $\pm0.0015$, $\pm0.003$ and
$\pm0.005$~a.u. complete the stencil in
Eq.~\eqref{eq:field-observables} with $h_F=0.001$~a.u.
Division by $h_F^2$ amplifies energy errors. For both figures
we therefore tightened the NeuralPFT SCF tolerances to $10^{-8}$
in relative density and $10^{-10}$~Ha in energy, with up to
80 iterations on the initial sweep.

At fixed geometry we start from the converged zero-field
NeuralPFT density and step through the fields in order of
increasing $|F|$, separately for each sign. We reuse the
preceding density coefficients and clear the DIIS history at
each field ($\eta=0.5$, six vectors). Figure~\ref{fig:carbon-chains}
uses the positive sweep through $+0.004$~a.u. We count the
initial density as the first cycle.

Of 750 planned NeuralPFT calculations in Fig.~\ref{fig:field-response},
736 converged, 13 failed and one was skipped because a failure
stopped the sweep in that direction. All 750 NeuralPFT-R
calculations converged on the initial sweep. For each observable we
require both NeuralPFT models to converge at every field entering
its evaluation, including both neighbouring fields for the
polarizability. We apply the same selection to MACE-POLAR-1
and the zero-response baseline.

For each method and geometry, $\Delta X(F)=X(F)-X(0)$
removes field-independent offsets in energy ($X=U$) and
force ($X=\mathbf F_A$). Absolute errors in forces and force
changes are averaged over all $3N$ Cartesian components
using PBE Hellmann--Feynman forces without a net-force
correction. The zero-response baseline sets
$\Delta\mathbf F=\mathbf 0$. Eight test geometries informed
the choice of Eq.~\eqref{eq:field-force}. On the remaining 42
geometries (335 matched pairs)
the force-change MAEs were 6.86, 6.59 and 68.39~meV\,\AA$^{-1}$
for NeuralPFT, NeuralPFT-R and MACE-POLAR-1, respectively.

\paragraph{Uncertainty.}
To preserve correlations among steps and states, the
bootstrap~\cite{bootstrap} resamples whole molecules in
Fig.~\ref{fig:qm9-learning-curves} (10,000 replicates) and
eligible families in Fig.~\ref{fig:mixed-pbe} (20,000
replicates). The pointwise 95\% percentile intervals use
fixed checkpoints and common resamples across models
(seed 42). Figure~\ref{fig:field-response} shows one sample
standard deviation across the available geometries per chain
at each field. Each point uses 25 geometries except for the
neutral chain at the largest fields. Polarizabilities use 17
geometries at $-0.004$ and 20 at $+0.004$~a.u. Other observables
use 24 at $+0.004$~a.u. Overall response MAEs weight each nonzero
geometry--field pair equally, with 387 pairs for polarizability
and 399 for all other observables.

\end{document}